\pdfoutput=1
\documentclass{aa}
\let\linenumbers\relax

\usepackage{txfonts}
\usepackage{graphicx}
\usepackage{xcolor}
\usepackage[colorlinks,citecolor=blue,urlcolor=blue,linkcolor=blue]{hyperref}

\newcommand{\GMAccelerationAlpha}{\ensuremath{0.0^{+7.4}_{-7.5}}}
\newcommand{\GMAccelerationDelta}{\ensuremath{-12.5^{+7.3}_{-7.3}}}
\newcommand{\GMAccelerationLimit}{\ensuremath{26}}
\newcommand{\GMAccelerationLimitFlat}{\ensuremath{23}}
\newcommand{\GMAccelerationLimitFull}{\ensuremath{4.5}}
\newcommand{\GMAccelerationPairedShift}{\ensuremath{0.09}}
\newcommand{\GMAccelerationPerspective}{\ensuremath{2.2 \times 10^{-10}}}
\newcommand{\GMAccelerationTransverse}{\ensuremath{8.77 \times 10^{-6}}}

\newcommand{\GMDiscDisplacement}{\ensuremath{0.08}}
\newcommand{\GMDiscDisplacementRadii}{\ensuremath{4}}
\newcommand{\GMDistance}{\ensuremath{2.226^{+0.055}_{-0.053}}}
\newcommand{\GMDistanceNoZeroPoint}{\ensuremath{2.541}}
\newcommand{\GMDistanceZeroPointDown}{\ensuremath{-0.068}}
\newcommand{\GMDistanceZeroPointUp}{\ensuremath{0.073}}
\newcommand{\GMDrawCount}{\ensuremath{819200}}

\newcommand{\GMEfficiencyAbdoFlare}{\ensuremath{0.316^{+0.027}_{-0.026}}}
\newcommand{\GMFrameOffsetDec}{\ensuremath{0.178^{+0.073}_{-0.073}}}
\newcommand{\GMFrameOffsetRA}{\ensuremath{0.242^{+0.070}_{-0.071}}}
\newcommand{\GMGaiaEnd}{\ensuremath{58852.6}}
\newcommand{\GMGaiaMeasurements}{\ensuremath{920}}
\newcommand{\GMGaiaSigmaHigh}{\ensuremath{0.115}}
\newcommand{\GMGaiaSigmaLow}{\ensuremath{0.088}}
\newcommand{\GMGaiaSigmaMedian}{\ensuremath{0.101}}
\newcommand{\GMGaiaStart}{\ensuremath{56976.3}}
\newcommand{\GMGaiaTransits}{\ensuremath{105}}
\newcommand{\GMInclination}{\ensuremath{149.25^{+0.97}_{-0.99}}}
\newcommand{\GMLuminosityAbdoFlare}{\ensuremath{(2.61^{+0.22}_{-0.21}) \times 10^{35}}}
\newcommand{\GMMassRatio}{\ensuremath{10.10^{+0.81}_{-0.70}}}
\newcommand{\GMMissionGain}{\ensuremath{1.4}}
\newcommand{\GMMissionPassages}{\ensuremath{3}}
\newcommand{\GMMissionTransits}{\ensuremath{227}}
\newcommand{\GMMissionWindowPrecision}{\ensuremath{0.015}}
\newcommand{\GMMissionWindowPrecisionRadii}{\ensuremath{0.7}}
\newcommand{\GMMissionWindowTransits}{\ensuremath{19}}
\newcommand{\GMNSSBothShift}{\ensuremath{0.81}}

\newcommand{\GMNSSFlagsShift}{\ensuremath{0.81}}

\newcommand{\GMNoColourShift}{\ensuremath{0.72}}

\newcommand{\GMNoEarlyShift}{\ensuremath{0.54}}

\newcommand{\GMNoPerCCDTermShift}{\ensuremath{0.10}}
\newcommand{\GMNoPerCCDTermWidthMax}{\ensuremath{0.94}}
\newcommand{\GMNoPerCCDTermWidthMin}{\ensuremath{0.87}}
\newcommand{\GMNode}{\ensuremath{191.4^{+1.4}_{-1.4}}}
\newcommand{\GMParallax}{\ensuremath{0.449^{+0.011}_{-0.011}}}
\newcommand{\GMPerCCDTerm}{\ensuremath{0.084}}

\newcommand{\GMProductionSteps}{\ensuremath{8000}}

\newcommand{\GMProperMotionDec}{\ensuremath{-0.5087^{+0.0055}_{-0.0056}}}

\newcommand{\GMPulsarAngularAxis}{\ensuremath{2.283^{+0.049}_{-0.049}}}
\newcommand{\GMPulsarMass}{\ensuremath{1.37^{+0.15}_{-0.14}}}
\newcommand{\GMPulsarMassNoZeroPoint}{\ensuremath{1.91}}
\newcommand{\GMPulsarMassZeroPointDown}{\ensuremath{-0.101}}
\newcommand{\GMPulsarMassZeroPointUp}{\ensuremath{0.114}}

\newcommand{\GMReferenceEpoch}{\ensuremath{57000.0}}

\newcommand{\GMScheduledTransits}{\ensuremath{123}}
\newcommand{\GMScheduledWindowTransits}{\ensuremath{8}}
\newcommand{\GMStarAngularAxis}{\ensuremath{0.226^{+0.016}_{-0.016}}}
\newcommand{\GMStarMass}{\ensuremath{13.8^{+1.2}_{-1.1}}}
\newcommand{\GMStarMassNoZeroPoint}{\ensuremath{19.2}}
\newcommand{\GMStarMassZeroPointDown}{\ensuremath{-1.00}}
\newcommand{\GMStarMassZeroPointUp}{\ensuremath{1.12}}
\newcommand{\GMStellarRVAmplitude}{\ensuremath{4.59^{+0.34}_{-0.34}}}
\newcommand{\GMThinning}{\ensuremath{5}}

\newcommand{\GMTotalMass}{\ensuremath{15.2^{+1.3}_{-1.2}}}
\newcommand{\GMTransitCommon}{\ensuremath{0.036}}
\newcommand{\GMTransitCommonShift}{\ensuremath{0.16}}
\newcommand{\GMTransitCommonWidthMax}{\ensuremath{1.28}}
\newcommand{\GMTransitCommonWidthMin}{\ensuremath{1.10}}
\newcommand{\GMTransitFormal}{\ensuremath{0.045}}
\newcommand{\GMTransitScatter}{\ensuremath{0.058}}
\newcommand{\GMVLBIEnd}{\ensuremath{57977.2}}
\newcommand{\GMVLBIEpochs}{\ensuremath{11}}
\newcommand{\GMVLBIMeasurements}{\ensuremath{22}}
\newcommand{\GMVLBISigmaMedian}{\ensuremath{0.149}}
\newcommand{\GMVLBIStart}{\ensuremath{56368.6}}
\newcommand{\GMWalkers}{\ensuremath{512}}
\newcommand{\GMWindowAfter}{\ensuremath{100}}
\newcommand{\GMWindowBefore}{\ensuremath{30}}
\newcommand{\GMWindowPrecision}{\ensuremath{0.023}}
\newcommand{\GMWindowPrecisionRadii}{\ensuremath{1.1}}
\newcommand{\GMWindowShift}{\ensuremath{0.1}}
\newcommand{\GMWindowTransits}{\ensuremath{6}}
\newcommand{\GMWindowVisitProbability}{\ensuremath{0.74}}
\newcommand{\GMWindowVisits}{\ensuremath{3}}
\newcommand{\GMWindowWidthRatio}{\ensuremath{1.16}}
\newcommand{\GMZeroPoint}{\ensuremath{-0.059}}
\newcommand{\GMZeroPointStep}{\ensuremath{0.015}}

\newcommand{\Msun}{\ensuremath{M_{\odot}}}

\begin{document}

\title{Weighing a young pulsar and its Be companion with \textit{Gaia} DR4, VLBI, and pulsar timing}

\titlerunning{Geometric masses in PSR\,B1259$-$63/LS\,2883}
\authorrunning{J.~Mold\'on et al.}

\author{J.~Mold\'on\inst{1}\corrauth{jmoldon@iaa.es}
  \and M.~Rib\'o\inst{2,3,4}
  \and J.~C.~A.~Miller-Jones\inst{5}
  \and A.~T.~Deller\inst{6}
  \and P.~Ramos\inst{7}}

\institute{Instituto de Astrof\'isica de Andaluc\'ia (IAA-CSIC), Glorieta de la Astronom\'ia s/n, E-18008 Granada, Spain
  \and Departament de F\'isica Qu\`antica i Astrof\'isica (FQA), Universitat de Barcelona (UB), c. Mart\'i i Franqu\`es, 1, E-08028 Barcelona, Spain
  \and Institut de Ci\`encies del Cosmos (ICCUB), Universitat de Barcelona (UB), c. Mart\'i i Franqu\`es, 1, E-08028 Barcelona, Spain
  \and Institut d'Estudis Espacials de Catalunya (IEEC), Edifici RDIT, Campus UPC, E-08860 Castelldefels (Barcelona), Spain
  \and International Centre for Radio Astronomy Research, Curtin University, GPO Box U1987, Perth, WA 6845, Australia
  \and Centre for Astrophysics and Supercomputing, Swinburne University of Technology, Hawthorn, VIC 3122, Australia
  \and National Astronomical Observatory of Japan, 2-21-1 Osawa, Mitaka, Tokyo 181-8588, Japan}

\date{Submitted to A\&A}

\abstract
{The eccentric gamma-ray binary PSR~B1259$-$63/LS~2883 pairs a young, non-recycled
pulsar with a rapidly rotating Be star. Their dynamical masses test models of
rotating massive-star atmospheres, binary evolution, and neutron-star birth
masses, but pulsar timing and radio astrometry track only the pulsar and leave
the mass ratio and individual masses degenerate.}
{We determine the component masses, mass ratio, and distance from orbital
geometry.}
{We jointly fit \textit{Gaia} DR4 epoch astrometry of LS~2883 and published very
long baseline interferometry (VLBI) positions of the pulsar, holding the pulsar
timing orbit fixed and accounting for the \textit{Gaia} parallax zero-point
correction. Measuring both reflex orbits yields the mass ratio and
inclination, which together with the timing mass function give both component
masses.}
{We obtain $M_\star = \GMStarMass$~\Msun{} for LS~2883 and
$M_{\mathrm p} = \GMPulsarMass$~\Msun{} for the pulsar, with a mass ratio of
\GMMassRatio{} and an inclination of \GMInclination$^\circ$, at a distance of
\GMDistance~kpc. The largest identified systematic, the tentative \textit{Gaia}
parallax zero-point, shifts both masses by 7--8~per~cent and the distance by
3~per~cent for a $\pm\GMZeroPointStep$~mas change. LS~2883 lies near the low-mass end of late-O
dwarfs, well below the earlier spectroscopic estimate, yet its published
luminosity, rescaled to this distance, is comparable to that of a 17~\Msun{}
dwarf. The joint orbit predicts
a stellar radial-velocity semi-amplitude of \GMStellarRVAmplitude~km\,s$^{-1}$.}
{Independent of the disc-veiled spectroscopic surface gravity, this mass and
distance constrain rotating-atmosphere and spectral-energy-distribution models
of a Be star in a post-supernova binary, including whether its high luminosity
arises from disc emission, rapid rotation, or mass transfer from the pulsar
progenitor. The mass of the young, non-recycled pulsar approximates its birth
mass and lies within core-collapse predictions. The predicted radial-velocity
amplitude sets the precision required for future optical spectroscopy.}


\maketitle

\section{Introduction}
\label{sec:introduction}

Dynamical masses provide the direct benchmark for atmosphere and evolutionary
models of massive stars and for core-collapse calculations of compact remnants,
yet they remain scarce for both classes of object. In the compilation of
\citet{Torres2010}, which lists 190 stars with masses and radii known to better
than 3~per~cent, only 17 exceed 10~\Msun. For neutron stars, the most precise
masses come predominantly from recycled pulsars in compact binaries where
relativistic timing effects separate the components, but prolonged accretion
obscures their birth masses. Wide binaries that pair a massive star with a
young, non-recycled pulsar can constrain both masses: a full orbital solution
yields a dynamical mass for the star, while the neutron star is expected to
retain a mass close to its birth value \citep{Ozel2016}.

PSR~B1259$-$63 was discovered as a 47.76~ms radio pulsar in a wide, highly
eccentric orbit with a period of $\approx 1237$~d and an eccentricity of
$\approx 0.87$ \citep{Johnston1992,Shannon2014}, around the emission-line star
LS~2883 \citep{Johnston1994}. The pulsar is rotation-powered, with a spin-down
luminosity of $8.26\times10^{35}$~erg\,s$^{-1}$ derived from the timing solution
of \citet{Shannon2014}. Unlike the neutron stars in Be/X-ray binaries, the pulsar
does not accrete from the stellar outflow. Its wind holds the outflow off, and
non-thermal emission arises at the shock between the two winds
\citep{Tavani1997,Dubus2013}. Radio pulsations are observed over most of the
orbit and disappear from about 16~days before to 15~days after periastron when
the pulsar passes behind the dense circumstellar disc
\citep{Melatos1995,Johnston2005,MillerJones2018}. These pulsations also identify
the compact object as a neutron star. Among gamma-ray binaries, radio pulsations
confirm a neutron star only here and in PSR~J2032$+$4127 \citep{Lyne2015}, and
transient pulsations have been reported from the direction of
LS~I~$+$61$^{\circ}$~303 \citep{Weng2022}. In others, such as LS~5039, the
nature of the compact object remains uncertain
\citep{Dubus2013,Yoneda2020,Kargaltsev2023}.

High-resolution optical spectroscopy classifies LS~2883 as an O9.5\,Ve star
\citep{Negueruela2011} surrounded by an equatorial decretion disc typical of
classical Be stars \citep{Rivinius2013}. Both rapid rotation and the disc
complicate a reliable spectroscopic mass determination. Near-critical rotation
causes strong gravity darkening, while the disc veils the optical continuum and
fills in the photospheric lines used to measure $\log g$. Estimating the mass
from the surface gravity and radius therefore carries the uncertainty of a
disc-veiled $\log g$ together with the adopted distance and extinction. Moreover,
deprojecting the rotational velocity requires the inclination of the stellar spin
axis, which need not match the orbital inclination. \citet{Negueruela2011}
estimated it from the timing mass function, assuming a 1.4~\Msun{} neutron star
and a $10^{\circ}$ orbit--disc tilt, and obtained $26.6^{+23.5}_{-10.5}$~\Msun{}
amidst large surface-gravity and disc-continuum uncertainties.

Radio observations of PSR~B1259$-$63 establish the pulsar's orbit independently
of the stellar atmosphere. Pulsar timing determines the projected pulsar orbit
to high precision and links both masses to the orbital inclination through the
mass function \citep{Shannon2014}. Very long baseline interferometry (VLBI)
astrometry of the pulsar broke part of this degeneracy by measuring an orbital
inclination of $i = 154 \pm 3^\circ$ and a distance of
$2.6^{+0.4}_{-0.3}$~kpc \citep{MillerJones2018}. Because both radio techniques
track the pulsar alone, the mass ratio $q = M_\star / M_{\mathrm p}$ remained
unmeasured, bounding the stellar mass between 15 and 31~\Msun{} for assumed
neutron-star masses of 1 to 3~\Msun{} \citep{MillerJones2018}.

The mass ratio can be measured directly from the reflex orbit of LS~2883. Since
both components trace similar ellipses about their common barycentre in inverse
proportion to their masses, the ratio of their semi-major axes gives
$q = a_{\mathrm p} / a_\star$. For the VLBI parameters, the angular semi-major axis of LS~2883 is roughly
70--430~$\mu$as, a signal that
\citet{MillerJones2018} noted should be detectable with \textit{Gaia}
\citep{GaiaMission2016}, whose epoch astrometry records the position of LS~2883
at each retained transit. \textit{Gaia} astrometry has already yielded dynamical
masses for dormant black holes and wide-orbit neutron-star candidates with
low-mass luminous companions \citep{ElBadry2023,GaiaBH3Discovery2024,ElBadry2024}.
Combining \textit{Gaia} DR4 epoch astrometry with VLBI and pulsar timing extends
this astrometric approach to a confirmed young neutron star orbiting a massive Be
star without assuming a mass for the luminous companion.

The orbital geometry and distance also constrain models of the multi-wavelength
non-thermal emission, which extends from radio to TeV energies. The unpulsed
radio and X-ray light curves peak twice per periastron passage near the disc
crossings \citep{Johnston2005,Chernyakova2020}, TeV emission is detected around
periastron by H.E.S.S. \citep{Aharonian2005,HESS2020}, and VLBI resolves the unpulsed
radio emission into a variable extended structure whose kinematical modelling
depends on the longitude of the ascending node and the distance
\citep{Moldon2011}. In the GeV band, \textit{Fermi}-LAT detected a bright
post-periastron flare in 2010 with no obvious counterpart at other wavelengths
\citep{Abdo2011}, and post-periastron flares recurred in subsequent passages
\citep{Chernyakova2020,Chernyakova2025}. The isotropic-equivalent luminosity of the brightest
flare peaks approaches or exceeds the pulsar spin-down power
\citep{Abdo2011,Johnson2018,MillerJones2018,Chernyakova2020},
and whether this requires extreme radiative efficiency or relativistic beaming
remains open \citep{Dubus2013}. An accurate distance sets the energetic scale
($\propto d^2$), while the inclination and sky orientation constrain the viewing
geometry of any outflow model.

In this paper, we jointly fit the \textit{Gaia} DR4 epoch astrometry of LS~2883
and the published VLBI positions of PSR~B1259$-$63 while holding the timing
orbit fixed, and determine the mass ratio, inclination, distance, and both
component masses without adopting an atmosphere or evolutionary mass for
LS~2883. While this manuscript was being finalised, \citet{Li2026} independently
analysed the same \textit{Gaia} DR4 observing interval and VLBI epochs without
applying a \textit{Gaia} parallax zero-point correction and with the timing
elements free rather than fixed, and reported $19.79^{+3.53}_{-3.35}$ and
$2.01^{+0.42}_{-0.36}$~\Msun{} for LS~2883 and the pulsar, respectively. We show
in Sect.~\ref{sec:robustness} that omitting the parallax zero-point accounts for
most of the difference in central masses.

\section{Observations and inference}
\label{sec:data}

\subsection{Observations}
\label{sec:observations}

Our fit combines two astrometric data sets. The \textit{Gaia} data consist of
\GMGaiaMeasurements{} per-CCD along-scan abscissae of LS~2883
(\textit{Gaia} DR4 \texttt{source\_id} 5862299960127967488), grouped into
\GMGaiaTransits{} transits spanning MJD~\GMGaiaStart{} to \GMGaiaEnd. Over the
same span the \textit{Gaia} Observation Forecast Tool
(GOST)\footnote{\url{https://gaia.esac.esa.int/gost/}} schedules
\GMScheduledTransits{} transits of the source. Of these, 119 appear in the DR4
epoch astrometry archive (the remainder falling in observing gaps or spacecraft
dead time) and 14 are excluded by the DR4 astrometric quality flags, leaving the
\GMGaiaTransits{} retained transits. The VLBI data comprise
\GMVLBIEpochs{} epochs of the pulsar's position from MJD~\GMVLBIStart{} to
\GMVLBIEnd, providing \GMVLBIMeasurements{} coordinate measurements in total.

We use the \textit{Gaia} DR4 epoch astrometry \citep{GaiaBrown2026}, retaining
the abscissae flagged as used by the astrometric solution
\citep[Sect.~5.1]{Hernandez2026}, the selection from which the DR4 parallax and
its zero-point correction were derived. DR4 reports no orbital solution for this
source in its non-single-star catalogue. Before entering the likelihood
individually (Sect.~\ref{sec:likelihood}), the abscissae receive two calibrations
from the DR4 catalogue. First, because the measured along-scan position depends
slightly on the stellar colour assumed during image fitting, the DR4
chromaticity (colour) calibration is applied by adjusting each abscissa by its
colour factor multiplied by the difference between the source's solved
pseudocolour and the effective wavenumber assumed in the initial astrometric
processing \citep[Appendix~D.1]{Hernandez2026}. Second, we apply the
\textit{Gaia} parallax zero-point $Z$, given in the catalogue from a tentative
model in magnitude, colour, and sky position \citep{Lindegren2026,Fabricius2026},
which for LS~2883 is $Z = \GMZeroPoint$~mas. Because the corrected parallax is
$\varpi_{\mathrm{DR4}} - Z$, this raises the DR4 single-star parallax of LS~2883
from $0.386 \pm 0.010$~mas to 0.445~mas, close to the \GMParallax~mas of the
joint fit (Sect.~\ref{sec:results}). Following
\citet[Sect.~2.1]{GaiaKervella2026}, we subtract $Z$ times the along-scan
parallax factor from each \textit{Gaia} abscissa and leave the VLBI positions
unchanged. Correcting the \textit{Gaia} observations directly rather than
shifting the fitted parallax afterwards is necessary because the physical
parallax $\varpi$ also converts the timing projected semi-major axis into the
angular pulsar orbit measured by VLBI: the \textit{Gaia} annual parallax signal
measures $\varpi + Z$, whereas the VLBI parallax and both angular orbits depend
on $\varpi$ alone. In the baseline fit, $Z$ is held fixed, and the sensitivity
of the results to it is quantified in Sect.~\ref{sec:robustness}.

The VLBI positions are those of \citet{MillerJones2018}, measured at 8.4~GHz
from the on-pulse emission alone and shifted from their adopted
\texttt{rfc\_2010c} position of the VLBI phase calibrator J1256$-$6449 to the
current Radio Fundamental Catalog solution \texttt{rfc\_2026c}
\citep{Petrov2025} before fitting (Appendix~\ref{sec:vlbi}). We adopt the full-precision total coordinate
uncertainties corresponding to their Table~2 and treat them as independent
one-sigma errors. We use MJD(TCB) for the \textit{Gaia} epochs and treat the
VLBI epochs as MJD(UTC) (Appendix~\ref{sec:astrometricmodel}).

\subsection{Model}
\label{sec:model}

We describe both the \textit{Gaia} along-scan abscissae of LS~2883 and the VLBI
positions of the pulsar with a single joint model. Its ten sampled parameters
are the barycentric reference position $(\alpha_0, \delta_0)$ at
MJD~\GMReferenceEpoch, the proper motion $(\mu_{\alpha^{*}}, \mu_\delta)$, the
parallax $\varpi$, the orbital inclination $i$ and longitude of the ascending
node $\Omega$, the mass ratio $q = M_\star/M_{\mathrm p}$, and two constant
reference-frame offsets between VLBI and \textit{Gaia}. The reference position
is that of the system barycentre in the \textit{Gaia}-tied frame, which differs
from both the instantaneous position of LS~2883 and its single-star catalogue
position. Our model assumes that the optical photocentre measured by
\textit{Gaia} coincides with the centre of mass of LS~2883, and we examine
possible displacements from the circumstellar disc in
Sect.~\ref{sec:photocentre}. Throughout,
on-sky right-ascension offsets and proper motions carry an asterisk,
$\alpha^{*}\equiv\alpha\cos\delta$ (as $\mu_{\alpha^{*}}$ and
$\Delta\alpha^{*}$), except for the reference coordinate $\alpha_0$ itself. The
full astrometric equations are given in Appendix~\ref{sec:astrometricmodel}.

We fix the orbital period $P$, periastron epoch $T_0$, eccentricity $e$,
longitude of periastron $\omega$, and projected pulsar semi-major axis
$x = a_{\mathrm p}\sin i/c$ (with $c$ the speed of light) at the timing values
of \citet{Shannon2014}. Their fractional uncertainties are $\lesssim 10^{-7}$,
negligible compared with our astrometric uncertainties. We also neglect the
small secular derivatives $\dot{x}$ and $\dot{\omega}$ of \citet{Shannon2014},
whose accumulated effect over our astrometric baseline is far below the
measurement uncertainties. Fixing them removes five
orbital degrees of freedom and allows the astrometric measurements to constrain
the orientation and relative sizes of the two orbits without introducing
appreciable bias.

The two components orbit their barycentre in opposite phase. The pulsar semi-major
axis $a_{\mathrm p} = xc/\sin i$ subtends $\theta_{\mathrm p} = a_{\mathrm p}\,\varpi$
on the sky ($\theta_{\mathrm p}$ and $\varpi$ in mas, $a_{\mathrm p}$ in au),
while the stellar orbit is smaller by the factor $q$,
$\theta_\star = \theta_{\mathrm p}/q$. From the timing mass function $f$ and
each posterior sample of $(q, i)$, we compute the component masses,
\begin{equation}
f = \frac{4\pi^2 (x c)^3}{G P^2}, \qquad
M_{\mathrm p} = \frac{f\,(1+q)^2}{q^3 \sin^3 i}, \qquad
M_\star = q\,M_{\mathrm p},
\label{eq:masses}
\end{equation}
where $G$ is the gravitational constant, together with the distance
$d = 1/\varpi$. We report the posterior median of each quantity together with
its 16th and 84th percentiles (68~per~cent credible interval).

\subsection{Likelihood}
\label{sec:likelihood}

The two data sets contribute independent Gaussian likelihood terms, detailed in
Appendix~\ref{sec:likelihoodmethod}. Each \textit{Gaia} abscissa carries its
delivered formal along-scan uncertainty, which has a median of
\GMGaiaSigmaMedian~mas (68~per~cent range \GMGaiaSigmaLow{} to
\GMGaiaSigmaHigh~mas). This uncertainty combines the image centroiding error
with the astrometric calibration excess noise. However, the DR4 error model
treats those calibration errors as uncorrelated across observations, which
\citet[Sect.~3.6.1]{Hernandez2026} note is only an approximation. In our data
for LS~2883, the residuals exceed the formal uncertainties on two timescales,
which we account for with two empirical error terms held fixed in the final fit.
Within individual transits, the CCD abscissae scatter about their transit mean
by roughly 1.3 times their delivered uncertainties, so we add a fixed term of
\GMPerCCDTerm~mas in quadrature to every per-CCD uncertainty before fitting.
When we then fit the data without the transit-level error, the transit-mean
residuals scatter by \GMTransitScatter~mas, exceeding the \GMTransitFormal~mas
implied by the inflated per-CCD uncertainties. Because this excess is shared by
all CCDs in a transit, we represent it with a correlated transit-level error
$\sigma_{\mathrm c} = \GMTransitCommon$~mas in Eq.~(\ref{eq:gaiacov}), the value
that reconciles the observed and expected scatter, and repeat the fit. Holding
both terms fixed leaves their estimation uncertainty outside our credible
intervals, and we quantify the sensitivity to omitting each term in
Sect.~\ref{sec:robustness}. With both terms included, the overall residual
scatter of each data set agrees with the adopted uncertainties, although some
individual \textit{Gaia} residuals are larger than expected under the Gaussian
model. Figure~\ref{fig:gaiaal} shows the resulting per-CCD and transit
uncertainties. We include no further noise terms, such as photocentre jitter,
correlations between transits, or an outlier mixture.

Each VLBI epoch contributes a two-dimensional Gaussian in
$(\alpha^{*}, \delta)$ using the per-coordinate uncertainties in
Appendix~\ref{sec:vlbi} (median \GMVLBISigmaMedian~mas), assuming diagonal
covariances because coordinate correlations are not published.

We include the two constant frame offsets, defined as VLBI minus \textit{Gaia}
in Eq.~(\ref{eq:frameoffsets}), in the VLBI model positions so that our solution
is expressed in the \textit{Gaia}-tied frame. These offsets capture the local
displacement between the two reference frames along this line of sight. Choosing
either instrument as the reference frame shifts $\alpha_0$, $\delta_0$, and the
offsets without affecting the masses, inclination, or parallax.

\subsection{Priors and sampling}
\label{sec:priors}

We adopt uniform priors within finite windows for all sampled parameters except
the inclination, for which we use an isotropic prior proportional to $\sin i$.
The windows are centred on the VLBI and timing reference orbit of
\citet{MillerJones2018}: $\pm10$~mas in each reference coordinate,
$\pm2$~mas\,yr$^{-1}$ in each proper-motion component, $\pm0.25$~mas in
parallax, $\pm20^{\circ}$ in $\Omega$, and $\pm12^{\circ}$ in $i$. For each
reference-frame offset, we adopt a uniform prior over $[-10, +10]$~mas. These
windows are wide enough that the posterior never approaches their bounds.
Because VLBI does not measure the mass ratio, we place its uniform prior over
0.2 to 5 times the value implied by the timing mass function at the VLBI
inclination for a $1.4$~\Msun{} neutron star, which defines a broad search box
without centring the prior on a specific pulsar mass. We initialise the walkers
near the reference orbit of \citet{MillerJones2018}, which enters only through
this initialisation and the placement of the prior windows, not through the
likelihood. The windows exclude no orientation compatible with the radio data:
the VLBI positions and timing orbit already fix $\Omega = 189 \pm 2^{\circ}$ and
the sense of motion \citep{MillerJones2018}, while the timing $\omega$ resolves
the $180^{\circ}$ node ambiguity (Appendix~\ref{sec:astrometricmodel}).

We sample the posterior with the affine-invariant ensemble sampler \texttt{emcee}
\citep{emcee2013}. Appendix~\ref{sec:diagnostics} details the sampler settings
and convergence checks, including chain length relative to the autocorrelation
time, acceptance fraction, and split-chain consistency.

\section{The astrometric solution and the masses}
\label{sec:results}

\begin{figure*}[htbp]
\centering
\includegraphics[width=\textwidth]{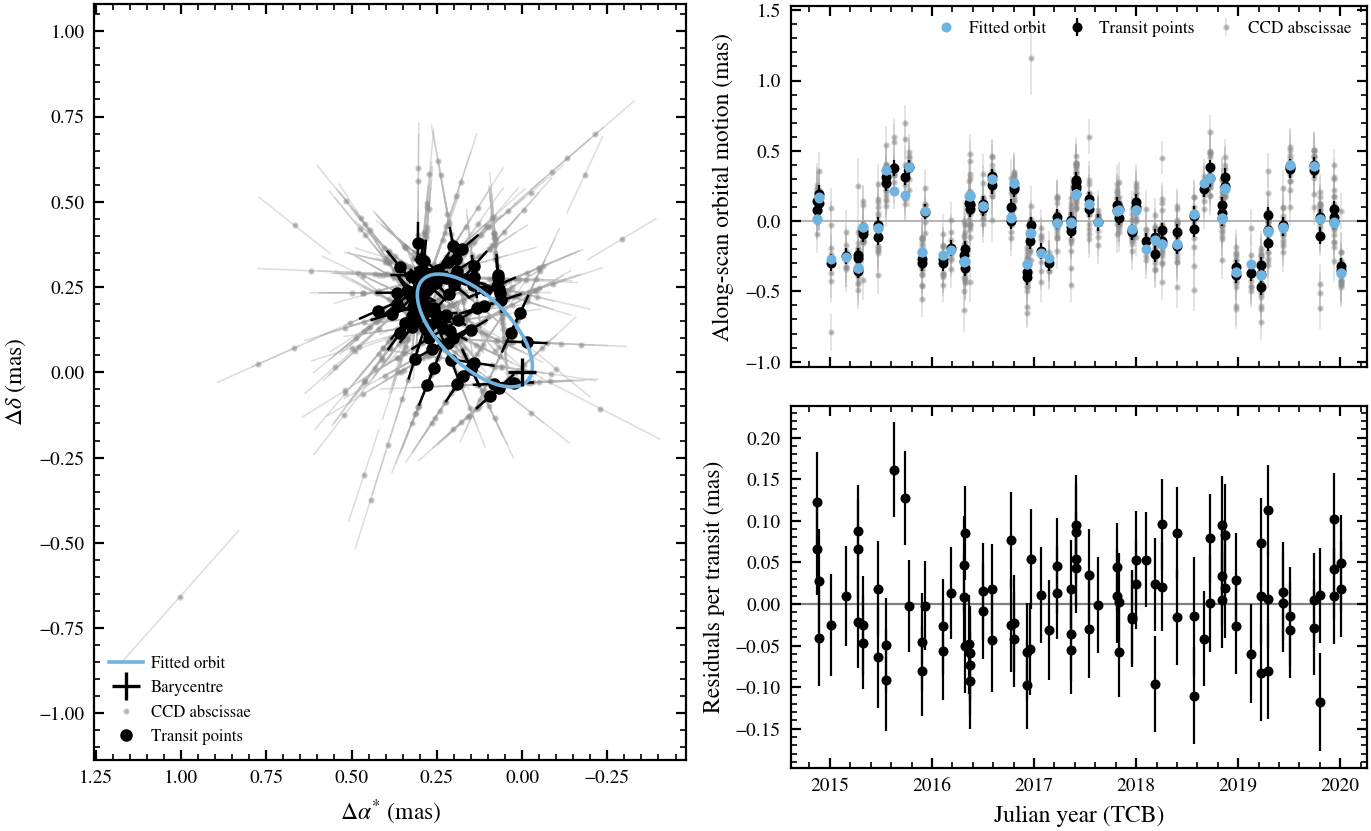}
\caption{\textit{Gaia} along-scan astrometric solution and residuals.
\emph{Left:} sky-plane view of the fitted LS~2883 orbit, with CCD abscissae and
transit points placed at each epoch's fitted position, displaced along the scan
direction by their along-scan residual, and drawn with $\pm1\sigma$ scan-axis
error bars (reconstructed for display only).
\emph{Upper right:} abscissae after subtracting the fitted position, proper
motion, and parallax. Per-CCD uncertainties include the excess term, and transit
points are inverse-variance transit means carrying the total covariance of
Eq.~(\ref{eq:gaiacov}).
\emph{Lower right:} transit-mean residuals from the fitted model.}
\label{fig:gaiaal}
\end{figure*}

\begin{figure}[htbp]
\centering
\includegraphics[width=\columnwidth]{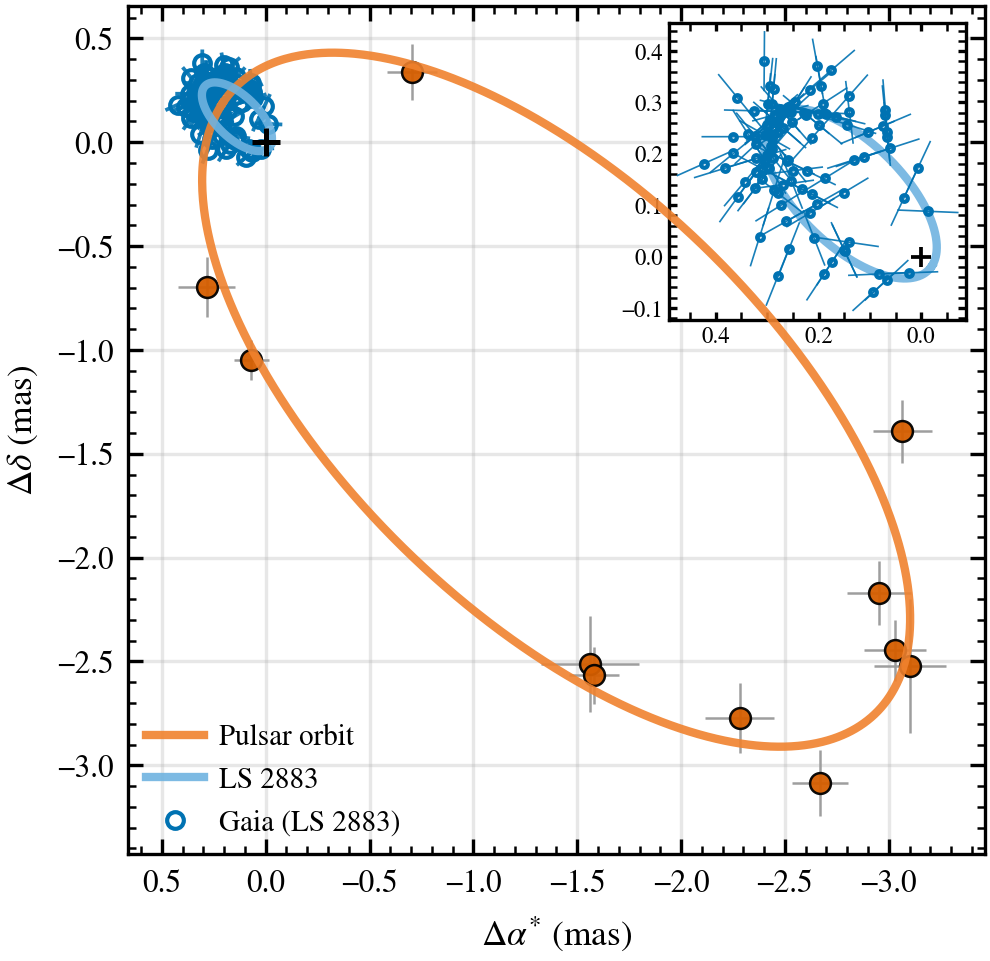}
\caption{Barycentric orbital motion on the sky after removing proper motion and
parallax, showing the VLBI pulsar positions (orange points) and the
\textit{Gaia} transit points reconstructed as in Fig.~\ref{fig:gaiaal} about the
barycentre (black cross). The inset enlarges the stellar orbit. Per-epoch
residuals are shown in Fig.~\ref{fig:positions}.}
\label{fig:orbits}
\end{figure}

Table~\ref{tab:solution} lists our full astrometric solution. We obtain a mass
ratio of $q = \GMMassRatio$, an orbital inclination of
$i = \GMInclination{}^{\circ}$, and a distance of $d = \GMDistance$~kpc
(parallax $\varpi = \GMParallax$~mas; Fig.~\ref{fig:parallax}).
Figure~\ref{fig:gaiaal} shows the \textit{Gaia} along-scan abscissae and
residuals, and Fig.~\ref{fig:orbits} shows the two reflex orbits on the sky
after removing proper motion and parallax. About the barycentre, the pulsar
traces an orbit of angular semi-major axis \GMPulsarAngularAxis~mas, while
LS~2883 traces a similar ellipse $q$ times smaller (\GMStarAngularAxis~mas).
Although this stellar reflex signal is comparable to the along-scan uncertainty
of a single CCD measurement, combining all \textit{Gaia} DR4 transits constrains
the stellar orbit clearly.

\begin{figure*}[htbp]
\centering
\includegraphics[width=\textwidth]{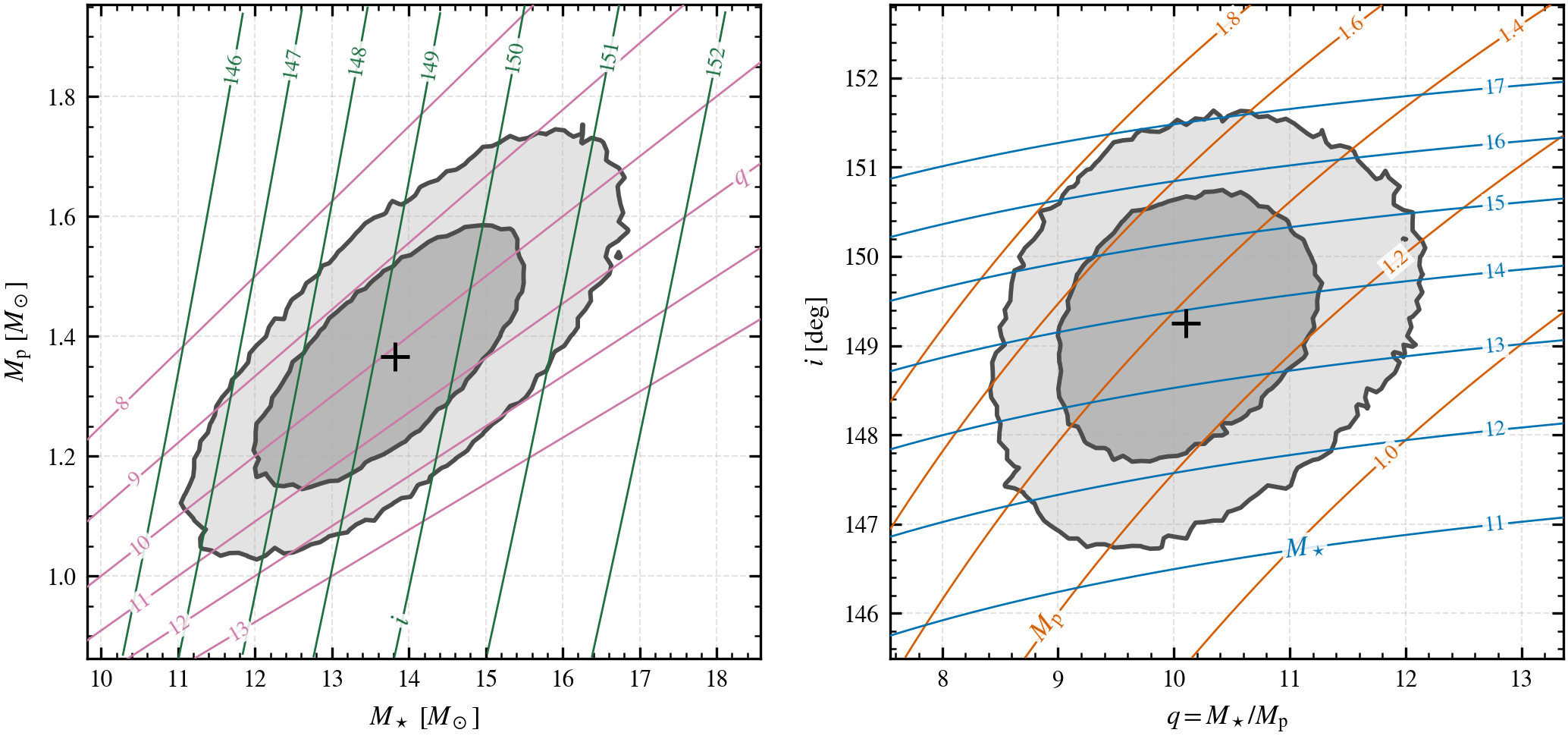}
\caption{Joint posterior of $(M_\star, M_{\mathrm p})$ (\emph{left}) and
$(q, i)$ (\emph{right}). Shaded contours enclose 68 and 95~per~cent of the
samples, and the cross marks the marginal medians. Thin curves mark constant
$q$ and $i$ (\emph{left}, for $i > 90^{\circ}$) and constant $M_\star$ and
$M_{\mathrm p}$ (\emph{right}) from Eq.~(\ref{eq:masses}).}
\label{fig:geometry}
\end{figure*}

From Eq.~(\ref{eq:masses}), we derive a stellar mass of
$M_\star = \GMStarMass$~\Msun{} and a pulsar mass of
$M_{\mathrm p} = \GMPulsarMass$~\Msun, with a posterior median total mass of
\GMTotalMass~\Msun. Figure~\ref{fig:geometry} shows the joint posterior of the
two masses and its projection onto the $(q, i)$ plane.

With the VLBI positions referenced to the current position of the VLBI
calibrator in the Radio Fundamental Catalog,
\texttt{rfc\_2026c}\footnote{\url{https://astrogeo.org/sol/rfc/rfc_2026c/}}
\citep{Petrov2025}, the fitted VLBI-minus-\textit{Gaia} reference-frame offset
is $(\Delta\alpha^{*}_{\mathrm{frame}}, \Delta\delta_{\mathrm{frame}}) =
(\GMFrameOffsetRA, \GMFrameOffsetDec)$~mas (Table~\ref{tab:solution}). The
absolute frame tie depends on the position uncertainty of the VLBI calibrator in
\texttt{rfc\_2026c} (0.40~mas in $\alpha^{*}$ and 0.59~mas in $\delta$, with
correlation 0.43; Appendix~\ref{sec:vlbi}), which is not included in the formal
fit uncertainties of Table~\ref{tab:solution}. Adding this uncertainty in
quadrature yields a frame tie of $(+0.24 \pm 0.40, +0.18 \pm 0.59)$~mas,
consistent with zero and limited by the VLBI calibrator position. No other
fitted parameter depends on it.

\begin{table*}[htbp]
\centering
\caption{Joint solution: fitted parameters and derived quantities, as posterior
medians with 68~per~cent credible intervals, and the timing values held fixed.
The frame offsets refer to the \texttt{rfc\_2026c}-referenced VLBI positions of
Table~\ref{tab:vlbi} and do not include the absolute position uncertainty of the
VLBI calibrator J1256$-$6449 (0.40~mas in $\alpha^{*}$ and 0.59~mas in
$\delta$; Sect.~\ref{sec:results}).}
\label{tab:solution}
\renewcommand{\arraystretch}{1.3}
\begin{tabular}{llcl}
\hline
\hline
Parameter & Symbol & Value & Unit \\
\hline
\multicolumn{4}{c}{Fitted: astrometric model} \\
Reference right ascension & $\alpha_0$ & \ensuremath{195.698493129^{+0.000000015}_{-0.000000015}} & deg \\
Reference declination & $\delta_0$ & \ensuremath{-63.8357311855^{+0.0000000060}_{-0.0000000061}} & deg \\
Proper motion, RA component & $\mu_{\alpha^{*}}$ & \ensuremath{-6.9874^{+0.0052}_{-0.0052}} & mas\,yr$^{-1}$ \\
Proper motion in declination & $\mu_{\delta}$ & \ensuremath{-0.5087^{+0.0055}_{-0.0056}} & mas\,yr$^{-1}$ \\
Parallax & $\varpi$ & \ensuremath{0.449^{+0.011}_{-0.011}} & mas \\
Frame offset, RA component & $\Delta\alpha^{*}_{\mathrm{frame}}$ & \ensuremath{0.242^{+0.070}_{-0.071}} & mas \\
Frame offset in declination & $\Delta\delta_{\mathrm{frame}}$ & \ensuremath{0.178^{+0.073}_{-0.073}} & mas \\
\hline
\multicolumn{4}{c}{Fitted: orbit} \\
Longitude of the ascending node & $\Omega$ & \ensuremath{191.4^{+1.4}_{-1.4}} & deg \\
Orbital inclination & $i$ & \ensuremath{149.25^{+0.97}_{-0.99}} & deg \\
Mass ratio & $q = M_{\star}/M_{\mathrm{p}}$ & \ensuremath{10.10^{+0.81}_{-0.70}} & -- \\
\hline
\multicolumn{4}{c}{Held fixed at the timing solution} \\
Orbital period & $P$ & \ensuremath{1236.724526} & day \\
Periastron epoch & $T_0$ & \ensuremath{53071.244729} & MJD \\
Eccentricity & $e$ & \ensuremath{0.8698797} & -- \\
Longitude of periastron & $\omega$ & \ensuremath{138.665013} & deg \\
Projected semi-major axis of the pulsar orbit & $x$ & \ensuremath{1296.27448} & lt-s \\
\hline
\multicolumn{4}{c}{Derived from the draws} \\
Distance & $d$ & \ensuremath{2.226^{+0.055}_{-0.053}} & kpc \\
Angular semi-major axis, LS~2883 & $\theta_{\star}$ & \ensuremath{0.226^{+0.016}_{-0.016}} & mas \\
Angular semi-major axis, pulsar & $\theta_{\mathrm{p}}$ & \ensuremath{2.283^{+0.049}_{-0.049}} & mas \\
Mass of LS~2883 & $M_{\star}$ & \ensuremath{13.8^{+1.2}_{-1.1}} & $M_{\odot}$ \\
Mass of the pulsar & $M_{\mathrm{p}}$ & \ensuremath{1.37^{+0.15}_{-0.14}} & $M_{\odot}$ \\
Total mass & $M_{\mathrm{tot}}$ & \ensuremath{15.2^{+1.3}_{-1.2}} & $M_{\odot}$ \\
Stellar RV semi-amplitude & $K_{\star}$ & \ensuremath{4.59^{+0.34}_{-0.34}} & km\,s$^{-1}$ \\
\hline
\hline
\end{tabular}
\tablefoot{The reference position, the proper motion and the frame offsets are defined at the astrometric reference epoch MJD~\ensuremath{57000.0}, a fixed convention of the coordinate model rather than a fitted or timing-measured quantity. Coordinates are in the \textit{Gaia}-tied reference frame. $\alpha_0$ and $\delta_0$ are the coordinates themselves; the proper motion and the frame offset are quoted as the on-sky component $\alpha\cos\delta$, marked with an asterisk. The frame offsets are the local positional offset of the VLBI frame from the \textit{Gaia}-tied frame along this line of sight, VLBI minus \textit{Gaia}, and they are added to the VLBI model positions. They are two translations for one target at one epoch, not an orientation of either frame. $\Omega$ is the longitude of the ascending node of the pulsar's orbit and $\omega$ its longitude of periastron; $x$ is the projected semi-major axis of the pulsar's orbit about the barycentre. $\theta_{\star}$ and $\theta_{\mathrm{p}}$ are the deprojected angular semi-major axes of the two barycentric orbits; their ratio is $q$. Fitted and derived quantities are medians with 16th--84th percentile ranges, each summarised separately from the draws. Fixed inputs are stated without an interval because this fit holds them fixed, which is not a claim that the timing solution measured them exactly.}
\end{table*}

\subsection{Mass uncertainty budget}
\label{sec:limits}

Taking natural logarithms turns Eq.~(\ref{eq:masses}) into an additive sum of
mass-ratio and inclination terms whose variations directly measure fractional
mass uncertainties ($\delta\ln M = \delta M / M$):
\begin{equation}
\begin{split}
\ln M_\star &= \ln f + 2\ln(1 + 1/q) - 3\ln(\sin i) , \\
\ln M_{\mathrm p} &= \ln M_\star - \ln q .
\end{split}
\label{eq:limits}
\end{equation}
Because $q \gg 1$, the term $2\ln(1+1/q)$ varies only weakly across the
posterior, so the stellar mass uncertainty is governed almost entirely by the
orbital inclination. By contrast, $M_{\mathrm p} = M_\star / q$ carries an
additional $-\ln q$ term, so the mass ratio and inclination contribute
comparably to the pulsar mass uncertainty. Because larger $i$ (smaller $\sin i$,
raising $M_\star$) correlates with larger $q$ in our posterior, the two
variations partly cancel in $M_{\mathrm p}$ and narrow its credible interval
relative to adding them in quadrature. In Fig.~\ref{fig:geometry},
constant-$M_\star$ curves therefore run nearly horizontally across the $(q, i)$
posterior, whereas constant-$M_{\mathrm p}$ curves cross it diagonally.
Equivalently, at fixed $x$ the inclination follows from the parallax and the
angular pulsar orbit, $\sin i = x c\,\varpi/\theta_{\mathrm p}$, and Kepler's
third law gives $M_\star + M_{\mathrm p} = [\theta_{\mathrm p}(1+1/q)/\varpi]^3/P^2$
(for masses in \Msun, angles in mas, and $P$ in yr): for a fixed angular orbit,
both masses scale as $\varpi^{-3}$.

\subsection{Sensitivity to the astrometric model}
\label{sec:robustness}

The credible intervals in Table~\ref{tab:solution} reflect our adopted noise and
calibration model. We examine how our solution responds to the main astrometric
choices below.

We first test the correlated transit-level error $\sigma_{\mathrm c}$ in
Eq.~(\ref{eq:gaiacov}) by comparing our baseline fit with a refit setting
$\sigma_{\mathrm c} = 0$. Including $\sigma_{\mathrm c}$ shifts the median
masses, mass ratio, inclination, and distance by at most
\GMTransitCommonShift{} posterior standard deviations, while widening their
68~per~cent credible intervals by factors of \GMTransitCommonWidthMin{} to
\GMTransitCommonWidthMax. Accounting for intra-transit correlation therefore
affects the precision of the measurement much more than its central values.

We also test for secular barycentric curvature by fitting two constant
sky-plane acceleration components jointly with the orbit. Under our adopted
frame model, zero lies inside their joint 95~per~cent credible region. The
95~per~cent credible upper limit on the acceleration magnitude is
\GMAccelerationLimit~$\mu$as\,yr$^{-2}$, and fitting the acceleration shifts the
masses, mass ratio, inclination, and distance by at most
\GMAccelerationPairedShift{} standard deviations.
Appendix~\ref{sec:acceleration} examines how this result depends on the CCD
selection and on allowing a differential proper motion between the
\textit{Gaia} and VLBI frames.

Because the \textit{Gaia} colour calibration and parallax zero-point $Z$ are
applied as fixed pre-fit calibrations (Sect.~\ref{sec:observations}), their
uncertainties are not included in the statistical credible intervals of
Table~\ref{tab:solution}. The parallax zero-point $Z$ enters the masses through
the inclination: a more negative $Z$ increases the parallax, which shrinks the
physical pulsar orbit corresponding to the VLBI angular orbit, increases
$\sin i$ at fixed $x$, and, at fixed angular orbit, lowers both masses as
$\varpi^{-3}$ (Sect.~\ref{sec:limits}). Because no formal zero-point uncertainty
is published for stars as bright as LS~2883, we adopt \GMZeroPointStep~mas as an
illustrative calibration scale, matching the residual discontinuities seen in DR4 open-cluster parallaxes at
$G < 10.5$ \citep[Sect.~4.2]{Fabricius2026}, though primarily for redder stars
than LS~2883 ($G = 9.65$, $G_{\mathrm{BP}} - G_{\mathrm{RP}} = 1.24$). Varying
$Z$ by $-\GMZeroPointStep$ or $+\GMZeroPointStep$~mas changes $M_\star$ by
\GMStarMassZeroPointDown{} or $+$\GMStarMassZeroPointUp~\Msun, $M_{\mathrm p}$
by \GMPulsarMassZeroPointDown{} or $+$\GMPulsarMassZeroPointUp~\Msun, and $d$
by \GMDistanceZeroPointDown{} or $+$\GMDistanceZeroPointUp~kpc, respectively.
These data cannot calibrate $Z$ directly. The VLBI parallax of
\citet{MillerJones2018}, $0.38 \pm 0.05$~mas, is independent of $Z$ and lies
closer to the uncorrected value, but is consistent with both. An independent
bright-star calibration favours the correction: from the \textit{Gaia} DR3
parallax corrected with the parallax bias estimate of \citet{MaizApellaniz2022},
\citet[Table~2.11]{CarreteroCastrillo2025} obtained a distance of
$2.18 \pm 0.11$~kpc, consistent with ours and substantially below the
\GMDistanceNoZeroPoint~kpc that our fit gives without the DR4 correction. This
DR3 estimate omits orbital motion and shares observations with DR4, although its
zero-point calibration was derived independently. To compare with \citet{Li2026},
who analysed the same \textit{Gaia} DR4 observing interval and VLBI epochs
without applying any parallax zero-point correction, we repeated our fit with $Z = 0$.
The resulting parallax agrees with their $0.40 \pm 0.01$~mas, and the masses,
$M_\star = \GMStarMassNoZeroPoint$~\Msun{} and
$M_{\mathrm p} = \GMPulsarMassNoZeroPoint$~\Msun, are close to their
$19.79^{+3.53}_{-3.35}$ and $2.01^{+0.42}_{-0.36}$~\Msun. Omitting $Z$ therefore
accounts for most of the difference in central masses. Their roughly twofold
wider fractional intervals are consistent with their weaker orbital constraints,
with timing priors on $P$ and $e$, while their CCD selection and noise model
also differ from those applied here.

We also test how the remaining calibration, noise, and data-selection choices
affect the masses, mass ratio, inclination, and distance. Refitting without the
\textit{Gaia} colour calibration (Sect.~\ref{sec:observations}) shifts these
quantities by at most \GMNoColourShift{} standard deviations. Omitting the
per-CCD excess term produces shifts of at most \GMNoPerCCDTermShift{} standard
deviations and narrows the intervals to \GMNoPerCCDTermWidthMin{}--%
\GMNoPerCCDTermWidthMax{} of their adopted widths. We further apply the stricter
CCD selection of the DR4 non-single-star processing, retaining only
\texttt{ccd\_proc\_flags} values of 0 or 8192, excluding transits before 2014
November 29, and recomputing the per-CCD term from the selected abscissae. This
shifts these quantities by at most \GMNSSBothShift{} standard deviations
(\GMNSSFlagsShift{} and \GMNoEarlyShift{} standard deviations when applying the
flag and date cuts separately). The largest shift in each test occurs in the distance, mass ratio, or pulsar
mass, whereas the stellar mass never sets the maximum shift and always moves
downwards. Removing either the single \textit{Gaia}
transit or the single VLBI epoch with the largest residual contribution shifts
the median masses, mass ratio, inclination, and distance by less than half a
posterior standard deviation without materially changing their interval widths.
These tests and the periastron photocentre check (Sect.~\ref{sec:photocentre})
leave the \textit{Gaia} parallax zero-point as the largest systematic
uncertainty we identify.

\section{Discussion}
\label{sec:discussion}

\subsection{The mass of LS~2883}

The geometric mass for LS~2883, $M_\star = \GMStarMass$~\Msun, lies below the
central values of earlier determinations: $26.6^{+23.5}_{-10.5}$~\Msun{} from
the non-local thermodynamic equilibrium (non-LTE) atmosphere analysis of
\citet{Negueruela2011} ($31$~\Msun{} for its non-rotating equivalent),
$16.8$~\Msun{} from the isochrone fit of \citet{Zhou2025}, and
$19.79^{+3.53}_{-3.35}$~\Msun{} from the zero-point-uncorrected geometric fit of
\citet{Li2026}. Its median also falls below the 15--31~\Msun{} range inferred by
\citet{MillerJones2018} from their 68~per~cent VLBI inclination limits for
assumed neutron-star masses of 1--3~\Msun. Relative to \citet{MillerJones2018},
the difference lies in the parallax rather than the VLBI orbit. Through
$\sin i = x c\,\varpi/\theta_{\mathrm p}$ (Sect.~\ref{sec:limits}), the angular
pulsar orbit combined with their VLBI parallax of 0.38~mas reproduces their
$154^{\circ}$, whereas the larger parallax lowers $i$ below their 68~per~cent
range while the ascending node ($\GMNode{}^{\circ}$) agrees with their
$189 \pm 2^{\circ}$. Even shifting the \textit{Gaia} parallax zero-point by
$+\GMZeroPointStep$~mas ($+$\GMStarMassZeroPointUp~\Msun;
Sect.~\ref{sec:robustness}) brings $M_\star$ only to the lower edge of the
\citet{MillerJones2018} range, well below the central spectroscopic and
uncorrected astrometric estimates.

Although lower than earlier estimates for this star, this mass is consistent with
its spectral type. The Galactic O-star calibration of \citet{Martins2005}
assigns an O9.5\,V star a spectroscopic mass of 15.6 or 16.5~\Msun{} on its
observational and theoretical temperature scales, respectively. In detached
eclipsing binaries, O9.5\,V components have dynamical masses of
15.0--17.0~\Msun{} measured to better than 3~per~cent \citep[V478~Cyg,
V573~Car~A, and V1034~Sco~A;][]{Pavlovski2018,Pavlovski2023}, while B0.5\,V
components span 11.9--16.1~\Msun{} \citep[CW~Cep and
AH~Cep;][]{Torres2010,Pavlovski2018}. LS~2883 therefore sits near the low-mass
end of late-O dwarfs, at the transition to the earliest B dwarfs. Dynamical
masses of B-type Be stars with stripped companions likewise agree with their
spectral types \citep{Klement2024}.

In the atmosphere analysis of \citet{Negueruela2011}, the mass followed from
$gR_\star^{2}/G$ using a disc-veiled surface gravity corrected for the
centrifugal term and a radius from the absolute magnitude. Their fitted gravity,
$\log g = 3.8^{+0.3}_{-0.2}$, alone spans a factor of three in mass, and their
apparent mass before rotational deprojection, $21.3^{+22.0}_{-9.0}$~\Msun,
already encompasses this value. The revised distance alone lowers this apparent
mass only to 20~\Msun. Their radius, however, is inferred from the total optical flux,
which includes continuum emission from the circumstellar disc
\citep{Rivinius2013}. Removing a disc contribution of 0.4~mag in $V$, as
modelled for a dense face-on disc \citep{Haubois2012}, reduces the radius by
17~per~cent and lowers their apparent mass to $\approx 14$~\Msun{} at the same
gravity. Their higher values stem from the rotation correction: deprojecting the
rotational velocity at a spin inclination of $\approx 35^{\circ}$ (from the
timing mass function for a $1.4$~\Msun{} neutron star and a $10^{\circ}$
orbit--disc tilt adopted from \citealt{Melatos1995}) raised the mass to $26.6$~\Msun, and
reconstructing a non-rotating equivalent yielded $31$~\Msun, which they noted
was somewhat high. That correction depends on the stellar spin inclination rather than on our
orbital inclination. From timing variations and the stellar parameters of
\citet{Negueruela2011}, \citet{Shannon2014} inferred a spin--orbit misalignment
of $35 \pm 7^{\circ}$ but a spin inclination of $i_S = 147 \pm 3^{\circ}$
($33 \pm 3^{\circ}$ from the line of sight), close to the $\approx 35^{\circ}$
adopted by \citet{Negueruela2011}. Reconciling the optical spectrum with our
dynamical mass therefore requires a smaller stellar radius than the total
optical flux implies, a smaller rotation correction, or a lower gravity, rather
than a different distance.

The inferred luminosity of LS~2883 is nevertheless high for this mass. Rescaled
to the geometric distance, the rotating model of \citet{Negueruela2011} gives
$\log(L_\star/L_\odot) = 4.76$, comparable to the 17~\Msun{} star V1034~Sco~A
\citep[$4.738 \pm 0.028$;][]{Pavlovski2023} and 0.3--0.5~dex brighter than the
13.1--15.1~\Msun{} eclipsing-binary dwarfs CW~Cep~A, AH~Cep~B (at
$13.69 \pm 0.21$~\Msun), and V573~Car~A
\citep{Torres2010,Pavlovski2018,Pavlovski2023}. Among the comparison dwarfs
below 17~\Msun, only the more evolved components of V478~Cyg (15.0--15.4~\Msun,
roughly halfway through the main sequence; \citealt{Pavlovski2018}) come within
0.1~dex. The illustrative 0.4~mag disc contribution discussed above would lower
$\log(L_\star/L_\odot)$ by 0.16~dex to 4.60, between V573~Car~A and V478~Cyg.
The lower mass also brings LS~2883 closer to critical rotation, strengthening
gravity darkening. As an illustrative substitution at the polar radius of
\citet{Negueruela2011} scaled to this distance ($7.8~R_\odot$), the Roche critical velocity
$(2GM_\star/3R_{\mathrm{pole}})^{1/2}$ is $\approx 470$~km\,s$^{-1}$, placing
their deprojected $\approx 450$~km\,s$^{-1}$ at 95~per~cent of critical
(87~per~cent at the disc-corrected radius), compared with 70~per~cent of the
critical linear velocity at their adopted mass and radius. At 95~per~cent of critical, a star viewed near its pole appears up to
0.65~mag brighter in $V$ than a non-rotating star of the same luminosity
\citep{Townsend2004}, whereas their rotation correction lowered the luminosity
by only 0.09~dex. Because the isochrone fit of \citet{Zhou2025} interprets the
\textit{Gaia} $G$ magnitude as a bare star on a cluster isochrone without
correcting for either effect, both could contribute to their 16.8~\Msun{} mass,
which carries no quoted uncertainty and lies above the 95~per~cent statistical
credible interval (excluding the zero-point systematic;
Sect.~\ref{sec:robustness}).

Any luminosity excess remaining after disc and viewing-angle corrections could
reflect the binary history of LS~2883. Because the pulsar progenitor exploded
first, LS~2883 probably accreted mass and angular momentum from it before the
supernova, as inferred for other early-type Be stars
\citep{Bodensteiner2020,Lechien2025}. Accretion would have spun
up LS~2883 -- consistent with the near-critical rotation suggested by our mass --
enriched its surface with CNO-processed material, and altered its internal
mixing \citep{Renzo2021}. A broader mass discrepancy, in which evolutionary
masses exceed spectroscopic or dynamical ones, is also seen in late-O stars
\citep{Markova2018} and massive eclipsing binaries, where enhanced near-core
mixing has been proposed to account for part of the luminosity excess
\citep{Tkachenko2020}. \citet{Negueruela2011} found the spectrum of LS~2883
consistent with a normal helium abundance but did not exclude slight enrichment.
Measuring surface nitrogen and helium abundances together with a disc-corrected
luminosity would therefore test whether the luminosity of LS~2883 reflects past
mass transfer or only its disc and gravity darkening.

No atmosphere analysis of LS~2883 has been published since
\citet{Negueruela2011}, as later optical and infrared work has focused on the
circumstellar disc \citep{vanSoelen2012,vanSoelen2016,Kawachi2021}.
With independent constraints on $M_\star = \GMStarMass$~\Msun{} and
$d = \GMDistance$~kpc, a joint fit to the photospheric line wings and spectral
energy distribution can test whether the disc contributes the $\approx 0.4$~mag
that would reconcile the apparent spectroscopic mass with our dynamical mass at
the adopted gravity. Because our mass and distance shift together with the
parallax zero-point ($g \propto M_\star/d^2$ at fixed angular radius), the
implied surface gravity shifts by $\pm 0.006$~dex for a $\pm\GMZeroPointStep$~mas
zero-point change (Sect.~\ref{sec:robustness}), against a statistical uncertainty
of 0.03~dex. The precision of this test is
therefore set by the spectroscopic gravity rather than by our astrometry.

Our geometric distance ($d = \GMDistance$~kpc) is compatible, allowing for the
parallax zero-point uncertainty (Sect.~\ref{sec:robustness}), with the distance
of $2.153 \pm 0.008$~kpc \citep{Hunt2024} to UBC~525, the open cluster proposed
by \citet{Zhou2025} as the birthplace of the binary. LS~2883 currently lies
$0.23^{\circ}$ ($8.6$~pc in projection) from the cluster centre, within its
projected tidal radius of $14.1$~pc and outside its half-number radius of
$r_{50} = 6.2$~pc \citep{Hunt2024}. Although our proper motion
(Table~\ref{tab:solution}) differs from the cluster mean of
$(-4.24 \pm 0.01, -1.18 \pm 0.01)$~mas\,yr$^{-1}$ \citep{Hunt2024} and rules out
present-day bound membership, the relative motion ($\approx 2.8$~mas\,yr$^{-1}$,
or $\approx 29$~km\,s$^{-1}$ at the cluster distance) points away from UBC~525
and traces back linearly in a common tangent plane to within $2.7$~pc
($0.4\,r_{50}$) of its centre $0.28$~Myr ago, fully consistent with the pulsar's
characteristic age of 0.33~Myr estimated from spin-down \citep{Shannon2014},
though a two-dimensional encounter does not by itself establish a common origin.
Characteristic ages assume a rapidly rotating newborn pulsar whose spin
evolution is governed solely by magnetic dipole braking. The former assumption
means the characteristic age is an upper limit, while departures from pure
dipole braking add further uncertainty. The formal proper-motion
uncertainties on this closest approach ($0.03$~pc and $0.001$~Myr) are
negligible compared with the cluster's finite extent and centre uncertainty. Our
distance uncertainty ($\approx 0.05$~kpc) is several times the cluster's tidal
radius, so the present line-of-sight separation, and hence the relative radial
velocity that a common origin $0.28$~Myr ago would require, remains
unconstrained. A three-dimensional traceback testing whether the binary
originated in UBC~525 therefore requires systemic radial velocities for both
LS~2883 (Sect.~\ref{sec:rv}) and the cluster, for which \citet{Hunt2024} report
no \textit{Gaia} DR3 radial velocities. If the binary formed in UBC~525, the
cluster age of $9^{+5}_{-3}$~Myr \citep{Hunt2024} would constrain the lifetime
of the pulsar progenitor.

\subsection{The pulsar}

Unlike the recycled millisecond pulsars that dominate precise neutron-star mass
compilations, PSR~B1259$-$63 has the spin period and inferred surface magnetic
field of a young, rotation-powered pulsar that has not been recycled
\citep{Ozel2016}. Although early timing across two periastron passages was
fitted with propeller spin-down episodes from the circumstellar disc
\citep{Manchester1995}, \citet{Shannon2014} account for 23~yr of timing with
steady spin-down, timing noise, and spin--orbit coupling without an accretion
torque. The observed stand-off shock between the pulsar and stellar winds
\citep{Moldon2011,Chernyakova2020} indicates that the pulsar wind currently
suppresses accretion, and \citet{Shannon2014} attribute
the marginal orbital period derivative to mass loss in the companion's wind.
Even continuous accretion at the Eddington rate
($\approx 2\times10^{-8}$~\Msun\,yr$^{-1}$) over the pulsar's 0.33~Myr
characteristic age would have added less than $0.01$~\Msun, more than an order
of magnitude below our uncertainty. Our dynamical mass of $M_{\mathrm p} = \GMPulsarMass$~\Msun{} therefore provides
a close estimate of the gravitational birth mass of a young pulsar in a wide
massive binary.

This mass lies within the core-collapse distributions
calculated by \citet{Sukhbold2016}, whose mean gravitational masses, weighted by
the initial mass function, span 1.38 to 1.41~\Msun{} across explosion-engine
calibrations. Our 68~per~cent half-width ($\approx 0.14$~\Msun) is several times
larger than those model differences and comparable to the 0.19~\Msun{}
dispersion fitted to slow-pulsar masses by \citet{Ozel2016}, so this single
measurement does not distinguish between explosion engines or progenitor
channels. It nonetheless adds a young neutron star with a dynamically measured
mass to population studies of birth masses from stripped-binary and single-star
progenitors \citep{Schneider2021,You2025}, where comparisons should use
gravitational rather than baryonic remnant masses. By contrast, the
$2.01^{+0.42}_{-0.36}$~\Msun{} pulsar mass obtained by \citet{Li2026} from the
same astrometric baseline would place PSR~B1259$-$63 among heavy neutron stars
near 2~\Msun. As shown in Sect.~\ref{sec:robustness}, omitting the
\textit{Gaia} DR4 parallax zero-point correction accounts for most of that
shift, whereas applying the catalogue calibration yields a canonical birth mass.

This solution also updates the dynamical inputs for reconstructing the supernova
that formed the pulsar. \citet{Shannon2014} fixed $M_{\mathrm p} = 1.4$~\Msun{}
and used the timing proper motion, including
$\mu_\delta = -4.4 \pm 1.4$~mas\,yr$^{-1}$. For systemic radial velocities of 0
and $-70$~km\,s$^{-1}$ relative to the local standard of rest, they obtained
natal kick speeds of $85 \pm 25$ and $130 \pm 20$~km\,s$^{-1}$, respectively,
together with companion masses of 23--24~\Msun. The pulsar mass agrees with
their 1.4~\Msun{} assumption, but the total post-supernova mass of
\GMTotalMass~\Msun{} is roughly 40~per~cent lower than the $\approx 25$~\Msun{}
of their solutions, shrinking the relative orbit to 5.6~au and lowering orbital
velocities by $\approx 15$~per~cent (both scaling as $M_{\mathrm{tot}}^{1/3}$
at fixed period). The astrometric proper motion in declination,
\GMProperMotionDec~mas\,yr$^{-1}$, agrees with \citet{MillerJones2018} and
differs from the timing value by 3.9~mas\,yr$^{-1}$, or 41~km\,s$^{-1}$ at this
distance. The \textit{Gaia} DR3 proper motion implies a transverse peculiar
velocity relative to Galactic rotation of only $9.6 \pm 2.5$~km\,s$^{-1}$
\citep[Table~2.11]{CarreteroCastrillo2025}. Because an instantaneous kick
$\mathbf{w}$ imparted to the pulsar contributes only $\mathbf{w}/(1+q)$ to the
binary centre-of-mass velocity, at $q = \GMMassRatio$ a 100~km\,s$^{-1}$ kick
adds only $\approx 9$~km\,s$^{-1}$ before projection and mass-loss recoil, so
this low transverse speed does not by itself exclude kicks of the magnitude
inferred by \citet{Shannon2014}. Reconstructing the progenitor orbit and natal
kick \citep[e.g.][]{Fortin2022} therefore requires the revised masses and proper motion together with the
systemic radial velocity (Sect.~\ref{sec:rv}), with an out-of-plane kick
component still required to produce the spin--orbit misalignment if the
pre-supernova spin was aligned with the orbit.

\subsection{Prospects for a stellar radial-velocity measurement}
\label{sec:rv}

With the timing orbit fixed, the stellar radial-velocity semi-amplitude depends
only on the mass ratio:
\begin{equation}
K_\star = \frac{2\pi c\,x}{P\,q\,\sqrt{1-e^2}}.
\end{equation}
Our solution predicts $K_\star = \GMStellarRVAmplitude$~km\,s$^{-1}$
(Table~\ref{tab:solution}). Because the parallax zero-point acts through the
inclination, $q$ and hence this prediction are nearly independent of $Z$. A
spectroscopic measurement of $K_\star$ would therefore provide a purely
dynamical check on $q$, independent of the astrometric systematics of
Sect.~\ref{sec:robustness}. Combined with our astrometric inclination, it would
further tighten $M_{\mathrm p}$, while leaving $M_\star$, which is limited by
$i$, nearly unchanged (Sect.~\ref{sec:limits}).

No orbital radial-velocity curve for LS~2883 has yet been published. The
spectroscopic parameters of \citet{Negueruela2011} rely on a single VLT/UVES
echelle spectrum from 2009 August and an intermediate-resolution spectrum from
2006, both taken far from periastron, at orbital phases where the radial
velocity changes slowly \citep{Shannon2014}. Subsequent monitoring of the 2014 periastron
passage (from 33~days before to 78~days after periastron) tracked the H$\alpha$
and He\,\textsc{i} disc emission profiles without measuring photospheric
velocities \citep{vanSoelen2016}. Even the systemic velocity remains uncertain:
two discordant values appeared in the literature until \citet{MillerJones2018}
suggested that the discrepancy arose from using the vacuum rather than the air
rest wavelength of H$\alpha$, and adopted a systemic velocity near zero.

\begin{figure}[htbp]
\centering
\includegraphics[width=\columnwidth]{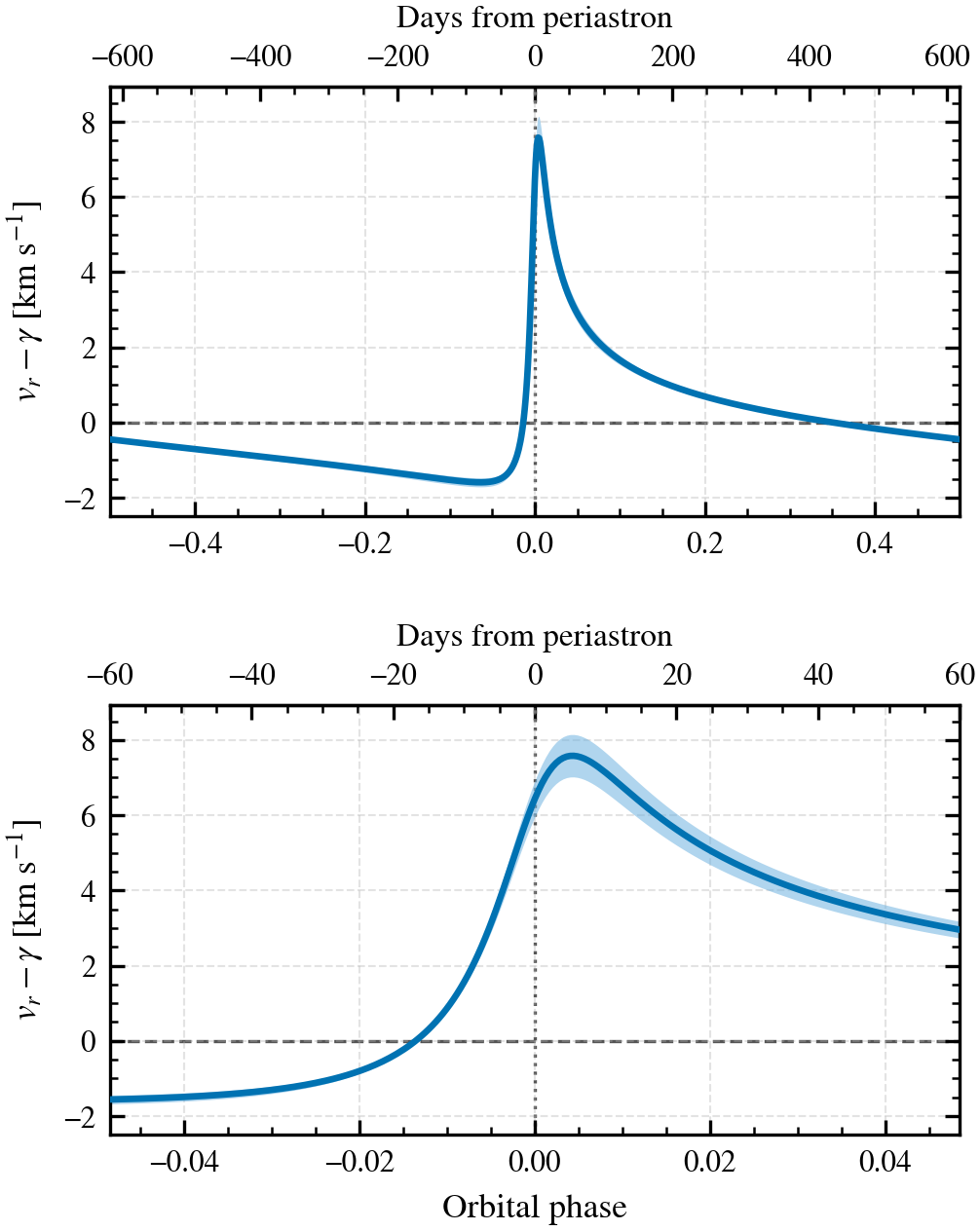}
\caption{Predicted radial velocity of LS~2883 relative to the unknown systemic
velocity $\gamma$ (positive receding) over the full orbit (\emph{upper}) and
near periastron (\emph{lower}). The curve and shading show the posterior median
and pointwise 16th--84th percentile envelope. The dotted line marks periastron.}
\label{fig:rv}
\end{figure}

Measuring a semi-amplitude of $\approx 4.6$~km\,s$^{-1}$ in LS~2883 will be
observationally challenging. Its photospheric lines are heavily broadened by
rotation ($v\sin i_S = 235 \pm 15$~km\,s$^{-1}$, rising to $260 \pm 15$~km\,s$^{-1}$
after fast-rotation corrections) and macroturbulence ($115 \pm 50$~km\,s$^{-1}$),
causing widespread blending \citep{Negueruela2011}. Although metallic absorption
lines remain usable, emission from the variable decretion disc veils the
continuum and contaminates several diagnostics \citep{Negueruela2011}. As shown
in Fig.~\ref{fig:rv}, almost all of the orbital velocity swing occurs within a
few weeks of periastron, precisely when the pulsar disrupts the circumstellar
disc \citep{vanSoelen2016}. Because line centroids can be measured to a small
fraction of the line width, repeated high-resolution spectroscopy of stable,
uncontaminated photospheric lines around periastron could nevertheless constrain
both the orbital semi-amplitude and the systemic velocity needed for
three-dimensional kinematics.

\subsection{Gamma-ray energetics}
\label{sec:energetics}

We re-evaluate the energetic requirement of the 2010 post-periastron GeV flare
(Sect.~\ref{sec:introduction}) using our geometric distance ($d = \GMDistance$~kpc).
We adopt the published \textit{Fermi}-LAT $\ge 100$~MeV energy flux averaged from
30 to 79~d after the 2010 periastron (MJD~55574.7 to 55623.7),
$(4.4 \pm 0.3_{\mathrm{stat}} \pm 0.7_{\mathrm{sys}}) \times
10^{-10}$~erg\,cm$^{-2}$\,s$^{-1}$ \citep[uncorrected for $\gamma\gamma$
absorption;][]{Abdo2011}, and $\dot{E} = 8.26\times10^{35}$~erg\,s$^{-1}$ from
the timing solution of \citet{Shannon2014} (for a $10^{45}$~g\,cm$^2$ moment of
inertia, neglecting the small kinematic correction). Propagating our posterior distance
samples together with Gaussian draws of the statistical flux uncertainty gives
an interval-averaged isotropic-equivalent luminosity of
$L_{\mathrm{iso}} = 4\pi d^2 F_E = \GMLuminosityAbdoFlare$~erg\,s$^{-1}$ and a
spin-down conversion fraction of
$\eta_\gamma = L_{\mathrm{iso}}/\dot{E} = \GMEfficiencyAbdoFlare$. Scaling the
flux separately to the ends of its published $\pm 16$~per~cent systematic range
shifts the median luminosity to $[2.19, 3.02]\times10^{35}$~erg\,s$^{-1}$ and
$\eta_\gamma$ to $[0.27, 0.37]$. Compared with the earlier VLBI distance of
$2.6^{+0.4}_{-0.3}$~kpc \citep{MillerJones2018}, our distance reduces the $d^2$
error contribution ($\approx 5$~per~cent at fixed zero-point) below both the
statistical (7~per~cent) and systematic (16~per~cent) \textit{Fermi}-LAT flux
uncertainties.

Even at the upper end of the flux systematic, the flare-averaged $\eta_\gamma$
remains well below unity. The brightest short-lived peaks place greater demands
on the pulsar's energy budget: \citet{Abdo2011} reported a highest single-day
flux whose isotropic luminosity is $\approx 0.9\,\dot{E}$ at our distance (exceeding
$\dot{E}$ at larger distances; \citealt{Johnson2018}), and the 2017 passage
showed even brighter peaks with spectral curvature and minute-scale variability
\citep{Johnson2018}. Because $\eta_\gamma$ assumes isotropic radiation, proposed
explanations invoke geometric beaming, Doppler boosting, or emission into a cone
\citep{Johnson2018,MillerJones2018,Chernyakova2020}, for which our measured
inclination constrains the viewing angle while the ascending node fixes the
sky-plane orientation of resolved radio and X-ray outflows.

\subsection{The optical photocentre}
\label{sec:photocentre}

Our astrometric model assumes that the optical photocentre measured by
\textit{Gaia} coincides with the centre of mass of LS~2883. Any constant
photocentre offset is absorbed into the reference-frame offsets. A slow drift
over years, such as from one-armed density waves in a Be disc
\citep{Carciofi2009}, is uncorrelated with orbital phase but could still project
partly onto the proper motion and orbit over a finite baseline. A displacement
directed towards the pulsar and scaling with the binary separation would be
degenerate with the stellar reflex orbit and bias $q$. However, the pulsar
truncates the disc \citep{Okazaki2011} and spends most of its orbit far outside
it, so sustained asymmetric emission towards the pulsar over the full orbit is
not expected. By contrast, a transient displacement near periastron, when the
pulsar crosses and perturbs the disc \citep{vanSoelen2016,Kawachi2021,Fujita2024},
would affect only the transits around periastron. For scale, taking
$R_\star = 9.7~R_\odot$ \citep{Negueruela2011}, if 10~per~cent of the optical
flux (comparable to the near-infrared brightening reported by
\citealt{Kawachi2021}) originated on one side of the disc at 40~stellar radii
(the millimetre-continuum radius modelled shortly after periastron by
\citealt{Fujita2024}), the photocentre would shift by
\GMDiscDisplacementRadii~stellar radii, or \GMDiscDisplacement~mas. This is a
generous upper scale, since the optical disc excess forms much closer to the
star than the millimetre continuum, though the actual \textit{Gaia}-band
asymmetry is unmeasured.

We test for a periastron displacement using the transits from \GMWindowBefore~days
before to \GMWindowAfter~days after periastron, covering the radio eclipse
(Sect.~\ref{sec:introduction}), disc disruption, and GeV flare
(Sect.~\ref{sec:energetics}). Our DR4 data cover one periastron passage with
\GMWindowTransits{} transits in this window, grouped into \GMWindowVisits{}
visits (transits separated by a few hours at the same scan angle) at 31, 41, and
85~d after the 2017 periastron, after the radio eclipse and during the
post-periastron disc-recovery and GeV-flare phase. If any
disc-induced displacement is constant across a few-hour visit, as expected
because the observed disc changes evolve over days to weeks
\citep{vanSoelen2016}, the visit-mean residuals give a nominal upper-tail
probability of \GMWindowVisitProbability{} under a $\chi^{2}$ distribution with
\GMWindowVisits{} degrees of freedom, including $\sigma_{\mathrm c}$ from
Sect.~\ref{sec:likelihood}. We therefore find no evidence for a photocentre
displacement in these post-periastron visits. Nevertheless, these transits carry substantial
orbital leverage: refitting without them widens the mass-ratio interval by a
factor of \GMWindowWidthRatio, with a largest median shift of approximately
\GMWindowShift{} posterior standard deviations. The periastron observations therefore
improve the precision of the mass ratio without evidence for a detectable
optical photocentre bias at \textit{Gaia} DR4 precision.

\subsection{Prospects with the complete \textit{Gaia} mission}
\label{sec:prospects}

\textit{Gaia} completed science observations on 2025 January 15, with the full
mission data scheduled for \textit{Gaia} DR5 no earlier than late
2030.\footnote{\url{https://www.cosmos.esa.int/web/gaia/release}} Over the full
mission from the start of our DR4 span, GOST schedules \GMMissionTransits{}
transits of LS~2883 compared with \GMScheduledTransits{} in DR4, including
\GMMissionWindowTransits{} transits inside the periastron window across
\GMMissionPassages{} passages (against \GMScheduledWindowTransits{} scheduled
over one passage here). For a similar usable fraction and per-transit
information content, the \textit{Gaia} along-scan precision on the stellar orbit
will improve roughly as the square root of the transit count, by a factor of
$\approx \GMMissionGain$. If we propagate this gain through our uncertainty
budget (Sect.~\ref{sec:limits}) with the existing VLBI positions held fixed, the
statistical uncertainty on the \textit{Gaia}-dominated mass ratio (and $K_\star$)
drops from $\sim 8$ to $\sim 5$--$6$~per~cent and that on the distance to
$< 2$~per~cent. The inclination, coupled to the fixed VLBI pulsar orbit,
tightens more modestly from $\approx 1.0^{\circ}$ to $\approx 0.9^{\circ}$, so
the statistical uncertainties on $M_\star$ and $M_{\mathrm p}$ fall from
$\sim 8.5$ to $\sim 7$ and from $\sim 11$ to $\sim 8$~per~cent, respectively.
Because the masses depend on the parallax through the inclination, realising
comparable gains in overall mass accuracy will depend as much on an improved DR5
bright-star zero-point calibration and additional VLBI epochs as on the extra
transits. On the same scaling, the combined along-scan precision of the
periastron photocentre test improves from \GMWindowPrecision~mas
(\GMWindowPrecisionRadii~stellar radii) to \GMMissionWindowPrecision~mas
(\GMMissionWindowPrecisionRadii~stellar radii). For barycentric acceleration,
appending simulated transits for the remaining scheduled mission epochs
(Appendix~\ref{sec:acceleration}) lowers the 95~per~cent upper limit from
\GMAccelerationLimit{} to \GMAccelerationLimitFull~$\mu$as\,yr$^{-2}$ for zero
true acceleration (median over five noise realisations).

\section{Conclusions}

By jointly fitting \textit{Gaia} DR4 epoch astrometry of LS~2883 and published
VLBI positions of PSR~B1259$-$63 with the pulsar timing orbit held fixed, we
have measured both component masses directly from orbital geometry. We obtain
$M_\star = \GMStarMass$~\Msun{} for LS~2883,
$M_{\mathrm p} = \GMPulsarMass$~\Msun{} for the pulsar, a mass ratio of
$q = \GMMassRatio$, an inclination of $i = \GMInclination{}^{\circ}$, and a
distance of $d = \GMDistance$~kpc. The largest systematic uncertainty we identify
is the \textit{Gaia} parallax zero-point: changing the adopted value
($Z = \GMZeroPoint$~mas) by $-\GMZeroPointStep$ or $+\GMZeroPointStep$~mas
shifts $M_\star$ by \GMStarMassZeroPointDown{} or
$+$\GMStarMassZeroPointUp~\Msun, $M_{\mathrm p}$ by
\GMPulsarMassZeroPointDown{} or $+$\GMPulsarMassZeroPointUp~\Msun, and $d$ by
\GMDistanceZeroPointDown{} or $+$\GMDistanceZeroPointUp~kpc, respectively.
Referred to the \texttt{rfc\_2026c} position of the VLBI calibrator, the fitted
VLBI-minus-\textit{Gaia} frame offset is $(+0.24 \pm 0.40, +0.18 \pm 0.59)$~mas
including the absolute position uncertainty of the VLBI calibrator, consistent
with zero.

The measured mass for LS~2883 is roughly half the earlier rotation-corrected
spectroscopic estimate and sits near the low-mass end of late-O dwarfs, at the
transition to early-B dwarfs. Disc continuum emission, gravity darkening, and
possibly internal mixing in a star that gained mass and angular momentum from
the pulsar progenitor may contribute to the high apparent optical luminosity of
LS~2883 relative to dwarfs of comparable mass. This mass and distance therefore
provide direct constraints for future rotating-atmosphere,
spectral-energy-distribution, and binary-evolution models of a Be star in a
post-supernova binary. For the young, non-recycled pulsar, the gravitational
mass of \GMPulsarMass~\Msun{} agrees with theoretical core-collapse birth-mass
distributions and updates the dynamical inputs for reconstructing the binary's
supernova history.

Finally, the joint orbit predicts a stellar radial-velocity semi-amplitude of
\GMStellarRVAmplitude~km\,s$^{-1}$. High-resolution spectroscopy around
periastron with a velocity precision well below this amplitude could
independently test $q$ and tighten $M_{\mathrm p}$. At fixed zero-point, the
improved distance also reduces the distance error in the 2010 GeV flare
luminosity below both the statistical and systematic \textit{Fermi}-LAT flux
uncertainties, while the measured inclination constrains the viewing angle for
beamed flare models and the ascending node fixes the sky-plane orientation of
resolved radio and X-ray outflows.

\section*{Data availability}

The \textit{Gaia} DR4 epoch astrometry for LS~2883 (\texttt{source\_id}
5862299960127967488) is publicly available through the ESA \textit{Gaia} Archive
(\url{https://gea.esac.esa.int/archive/}). The full-precision VLBI positions of
PSR~B1259$-$63 from \citet{MillerJones2018}, shifted to the \texttt{rfc\_2026c}
position of J1256$-$6449, are provided in Table~\ref{tab:vlbi}.

\begin{acknowledgements}
This work has made use of data from the European Space Agency (ESA) mission
\textit{Gaia} (\url{https://www.cosmos.esa.int/gaia}), processed by the
\textit{Gaia} Data Processing and Analysis Consortium (DPAC,
\url{https://www.cosmos.esa.int/web/gaia/dpac/consortium}). Funding for the DPAC
has been provided by national institutions, in particular the institutions
participating in the \textit{Gaia} Multilateral Agreement.
JM acknowledges financial support from the Spanish grant PID2023-147883NB-C21,
funded by MCIU/AEI/10.13039/501100011033, as well as support through
``ERDF A way of making Europe'' and by the ``European Union'', and from the
Severo Ochoa grant CEX2021-001131-S funded by
MCIN/AEI/10.13039/501100011033.
JM acknowledges the Spanish Prototype of an SRC (SPSRC) service and support
funded by the Ministerio de Ciencia, Innovaci\'on y Universidades (MICIU), by
the Junta de Andaluc\'ia, by the European Regional Development Fund (ERDF) and
by the European Union NextGenerationEU/PRTR; the SPSRC acknowledges financial
support from the Agencia Estatal de Investigaci\'on (AEI) through the ``Center
of Excellence Severo Ochoa'' award to the Instituto de Astrof\'isica de
Andaluc\'ia (IAA-CSIC) (SEV-2017-0709) and from the grant CEX2021-001131-S
funded by MICIU/AEI/10.13039/501100011033.
MR acknowledges financial support from the State Agency for Research of the
Spanish Ministry of Science and Innovation under grants
PID2025-168247NB-C41/AEI/10.13039/501100011033/ERDF/EU and
PID2022-138172NB-C43/AEI/10.13039/501100011033/ERDF/EU, through the Unit of
Excellence Mar\'ia de Maeztu 2025--2029 award to the Institute of Cosmos
Sciences (CEX2024-001451-M, MICIU/AEI/10.13039/501100011033), and from
Departament de Recerca i Universitats of Generalitat de Catalunya through grant
2025SGR01646.
Large language model tools were used under the authors' direction to assist with
code testing, verification, plotting, workflow automation, and language editing.
All scientific design, core analysis, and interpretation are the authors' own
work.
\end{acknowledgements}

\bibliographystyle{aa}
\bibliography{references}

\begin{thebibliography}{69}
\expandafter\ifx\csname natexlab\endcsname\relax\def\natexlab#1{#1}\fi

\bibitem[{{Abdo} {et~al.}(2011)}]{Abdo2011}
{Abdo}, A.~A. {et~al.} 2011, ApJL, 736, L11

\bibitem[{{Aharonian} {et~al.}(2005)}]{Aharonian2005}
{Aharonian}, F. {et~al.} 2005, A\&A, 442, 1

\bibitem[{{Astropy Collaboration}(2022)}]{astropy2022}
{Astropy Collaboration}. 2022, ApJ, 935, 167

\bibitem[{{Bodensteiner} {et~al.}(2020){Bodensteiner}, {Shenar}, \&
  {Sana}}]{Bodensteiner2020}
{Bodensteiner}, J., {Shenar}, T., \& {Sana}, H. 2020, A\&A, 641, A42

\bibitem[{{Carciofi} {et~al.}(2009){Carciofi}, {Okazaki}, {le Bouquin},
  {\v{S}tefl}, {Rivinius}, {Baade}, {Bjorkman}, \& {Hummel}}]{Carciofi2009}
{Carciofi}, A.~C., {Okazaki}, A.~T., {le Bouquin}, J.-B., {et~al.} 2009, A\&A,
  504, 915

\bibitem[{{Carretero-Castrillo}(2025)}]{CarreteroCastrillo2025}
{Carretero-Castrillo}, M. 2025, PhD thesis, Universitat de Barcelona,
  {\url{https://hdl.handle.net/2445/223635}}

\bibitem[{{Chernyakova} {et~al.}(2020){Chernyakova}, {Malyshev}, {Mc Keague},
  {van Soelen}, {Marais}, {Martin-Carrillo}, \& {Murphy}}]{Chernyakova2020}
{Chernyakova}, M., {Malyshev}, D., {Mc Keague}, S., {et~al.} 2020, MNRAS, 497,
  648

\bibitem[{{Chernyakova} {et~al.}(2025){Chernyakova}, {Malyshev}, {van Soelen},
  {Finn Gallagher}, {Matchett}, {Russell}, {van den Eijnden}, {Lower},
  {Johnston}, {Tsygankov}, {Salganik}, \& {Shebalkova}}]{Chernyakova2025}
{Chernyakova}, M., {Malyshev}, D., {van Soelen}, B., {et~al.} 2025, MNRAS, 536,
  247

\bibitem[{{Dubus}(2013)}]{Dubus2013}
{Dubus}, G. 2013, A\&ARv, 21, 64

\bibitem[{{El-Badry} {et~al.}(2024){El-Badry}, {Rix}, {Latham}, {Shahaf},
  {Mazeh}, {Bieryla}, {Buchhave}, {Andrae}, {Yamaguchi}, {Isaacson}, {Howard},
  {Savino}, \& {Ilyin}}]{ElBadry2024}
{El-Badry}, K., {Rix}, H.-W., {Latham}, D.~W., {et~al.} 2024, Open J.
  Astrophys., 7, 58

\bibitem[{{El-Badry} {et~al.}(2023){El-Badry}, {Rix}, {Quataert}, {Howard},
  {Isaacson}, {Fuller}, {et~al.}}]{ElBadry2023}
{El-Badry}, K., {Rix}, H.-W., {Quataert}, E., {et~al.} 2023, MNRAS, 518, 1057

\bibitem[{{Fabricius} {et~al.}(2026){Fabricius}, {Babusiaux}, {Luri},
  {et~al.}}]{Fabricius2026}
{Fabricius}, C., {Babusiaux}, C., {Luri}, X., {et~al.} 2026, arXiv e-prints
  [\eprint[arXiv]{2612.02792}]

\bibitem[{{Foreman-Mackey} {et~al.}(2013){Foreman-Mackey}, {Hogg}, {Lang}, \&
  {Goodman}}]{emcee2013}
{Foreman-Mackey}, D., {Hogg}, D.~W., {Lang}, D., \& {Goodman}, J. 2013, PASP,
  125, 306

\bibitem[{{Fortin} {et~al.}(2022){Fortin}, {Garc{\'\i}a}, {Chaty},
  {Chassande-Mottin}, \& {Simaz Bunzel}}]{Fortin2022}
{Fortin}, F., {Garc{\'\i}a}, F., {Chaty}, S., {Chassande-Mottin}, E., \& {Simaz
  Bunzel}, A. 2022, A\&A, 665, A31

\bibitem[{{Fujita} {et~al.}(2024){Fujita}, {Kawachi}, {Okazaki}, {Nagai},
  {Kawanaka}, \& {Akahori}}]{Fujita2024}
{Fujita}, Y., {Kawachi}, A., {Okazaki}, A.~T., {et~al.} 2024, ApJL, 977, L22

\bibitem[{{Gaia Collaboration} {et~al.}(2026{\natexlab{a}}){Gaia
  Collaboration}, {Brown}, {Vallenari}, {et~al.}}]{GaiaBrown2026}
{Gaia Collaboration}, {Brown}, A.~G.~A., {Vallenari}, A., {et~al.}
  2026{\natexlab{a}}, A\&A [\eprint[arXiv]{2612.06191}], in press

\bibitem[{{Gaia Collaboration} {et~al.}(2026{\natexlab{b}}){Gaia
  Collaboration}, {Kervella}, {et~al.}}]{GaiaKervella2026}
{Gaia Collaboration}, {Kervella}, P., {et~al.} 2026{\natexlab{b}}, A\&A
  [\eprint[arXiv]{2612.03619}], in press

\bibitem[{{Gaia Collaboration} {et~al.}(2021){Gaia Collaboration}, {Klioner},
  {et~al.}}]{GaiaAcceleration2021}
{Gaia Collaboration}, {Klioner}, S.~A., {et~al.} 2021, A\&A, 649, A9

\bibitem[{{Gaia Collaboration} {et~al.}(2024){Gaia Collaboration}, {Panuzzo},
  {Mazeh}, {Arenou}, {et~al.}}]{GaiaBH3Discovery2024}
{Gaia Collaboration}, {Panuzzo}, P., {Mazeh}, T., {Arenou}, F., {et~al.} 2024,
  A\&A, 686, L2

\bibitem[{{Gaia Collaboration} {et~al.}(2016){Gaia Collaboration}, {Prusti},
  {et~al.}}]{GaiaMission2016}
{Gaia Collaboration}, {Prusti}, T., {et~al.} 2016, A\&A, 595, A1

\bibitem[{{Halbwachs} {et~al.}(2023){Halbwachs}, {Pourbaix}, {Arenou},
  {Galluccio}, {Guillout}, {Bauchet}, {Marchal}, {Sadowski}, \&
  {Teyssier}}]{Halbwachs2023}
{Halbwachs}, J.-L., {Pourbaix}, D., {Arenou}, F., {et~al.} 2023, A\&A, 674, A9

\bibitem[{{Harris} {et~al.}(2020){Harris}, {Millman}, {van der Walt},
  {et~al.}}]{numpy2020}
{Harris}, C.~R., {Millman}, K.~J., {van der Walt}, S.~J., {et~al.} 2020,
  Nature, 585, 357

\bibitem[{{Haubois} {et~al.}(2012){Haubois}, {Carciofi}, {Rivinius}, {Okazaki},
  \& {Bjorkman}}]{Haubois2012}
{Haubois}, X., {Carciofi}, A.~C., {Rivinius}, T., {Okazaki}, A.~T., \&
  {Bjorkman}, J.~E. 2012, ApJ, 756, 156

\bibitem[{{Hern{\'a}ndez} {et~al.}(2026){Hern{\'a}ndez}, {Lindegren},
  {Klioner}, {et~al.}}]{Hernandez2026}
{Hern{\'a}ndez}, J., {Lindegren}, L., {Klioner}, S., {et~al.} 2026, A\&A
  [\eprint[arXiv]{2612.03167}], in press

\bibitem[{{H.E.S.S. Collaboration} {et~al.}(2020){H.E.S.S. Collaboration},
  {Abdalla}, {et~al.}}]{HESS2020}
{H.E.S.S. Collaboration}, {Abdalla}, H., {et~al.} 2020, A\&A, 633, A102

\bibitem[{{Holl} {et~al.}(2023){Holl}, {Sozzetti}, {Sahlmann}, {Giacobbe},
  {S{\'e}gransan}, {Unger}, {Delisle}, {Barbato}, {Lattanzi}, {Morbidelli}, \&
  {Sosnowska}}]{Holl2023}
{Holl}, B., {Sozzetti}, A., {Sahlmann}, J., {et~al.} 2023, A\&A, 674, A10

\bibitem[{{Hunt} \& {Reffert}(2024)}]{Hunt2024}
{Hunt}, E.~L. \& {Reffert}, S. 2024, A\&A, 686, A42

\bibitem[{{Hunter}(2007)}]{matplotlib2007}
{Hunter}, J.~D. 2007, Computing in Science and Engineering, 9, 90

\bibitem[{{Johnson} {et~al.}(2018){Johnson}, {Wood}, {Kerr}, {Corbet},
  {Cheung}, {Ray}, \& {Omodei}}]{Johnson2018}
{Johnson}, T.~J., {Wood}, K.~S., {Kerr}, M., {et~al.} 2018, ApJ, 863, 27

\bibitem[{{Johnston} {et~al.}(2005){Johnston}, {Ball}, {Wang}, \&
  {Manchester}}]{Johnston2005}
{Johnston}, S., {Ball}, L., {Wang}, N., \& {Manchester}, R.~N. 2005, MNRAS,
  358, 1069

\bibitem[{{Johnston} {et~al.}(1992){Johnston}, {Manchester}, {Lyne}, {Bailes},
  {Kaspi}, {Qiao}, \& {D'Amico}}]{Johnston1992}
{Johnston}, S., {Manchester}, R.~N., {Lyne}, A.~G., {et~al.} 1992, ApJL, 387,
  L37

\bibitem[{{Johnston} {et~al.}(1994){Johnston}, {Manchester}, {Lyne},
  {Nicastro}, \& {Spyromilio}}]{Johnston1994}
{Johnston}, S., {Manchester}, R.~N., {Lyne}, A.~G., {Nicastro}, L., \&
  {Spyromilio}, J. 1994, MNRAS, 268, 430

\bibitem[{{Kargaltsev} {et~al.}(2023){Kargaltsev}, {Hare}, {Volkov}, \&
  {Lange}}]{Kargaltsev2023}
{Kargaltsev}, O., {Hare}, J., {Volkov}, I., \& {Lange}, A. 2023, ApJ, 958, 79

\bibitem[{{Kawachi} {et~al.}(2021){Kawachi}, {Moritani}, {Okazaki}, {Yoshida},
  \& {Suzuki}}]{Kawachi2021}
{Kawachi}, A., {Moritani}, Y., {Okazaki}, A.~T., {Yoshida}, H., \& {Suzuki}, K.
  2021, PASJ, 73, 545

\bibitem[{{Klement} {et~al.}(2024){Klement}, {Rivinius}, {Gies}, {Baade},
  {M{\'e}rand}, {Monnier}, {Schaefer}, {Lanthermann}, {Anugu}, {Kraus}, \&
  {Gardner}}]{Klement2024}
{Klement}, R., {Rivinius}, T., {Gies}, D.~R., {et~al.} 2024, ApJ, 962, 70

\bibitem[{{Lechien} {et~al.}(2025){Lechien}, {de Mink}, {Valli}, {Rubio}, {van
  Son}, {Klement}, {Jin}, \& {Pols}}]{Lechien2025}
{Lechien}, T., {de Mink}, S.~E., {Valli}, R., {et~al.} 2025, ApJL, 990, L51

\bibitem[{{Li} {et~al.}(2026){Li}, {Shen}, {Lin}, {et~al.}}]{Li2026}
{Li}, Y., {Shen}, X., {Lin}, Z., {et~al.} 2026, arXiv e-prints
  [\eprint[arXiv]{2612.15999}]

\bibitem[{{Lindegren} {et~al.}(2026)}]{Lindegren2026}
{Lindegren}, L. {et~al.} 2026, A\&A, in press

\bibitem[{{Lyne} {et~al.}(2015){Lyne}, {Stappers}, {Keith}, {Ray}, {Kerr},
  {Camilo}, \& {Johnson}}]{Lyne2015}
{Lyne}, A.~G., {Stappers}, B.~W., {Keith}, M.~J., {et~al.} 2015, MNRAS, 451,
  581

\bibitem[{{Ma{\'\i}z Apell{\'a}niz}(2022)}]{MaizApellaniz2022}
{Ma{\'\i}z Apell{\'a}niz}, J. 2022, A\&A, 657, A130

\bibitem[{{Manchester} {et~al.}(1995){Manchester}, {Johnston}, {Lyne},
  {D'Amico}, {Bailes}, \& {Nicastro}}]{Manchester1995}
{Manchester}, R.~N., {Johnston}, S., {Lyne}, A.~G., {et~al.} 1995, ApJL, 445,
  L137

\bibitem[{{Markova} {et~al.}(2018){Markova}, {Puls}, \& {Langer}}]{Markova2018}
{Markova}, N., {Puls}, J., \& {Langer}, N. 2018, A\&A, 613, A12

\bibitem[{{Martins} {et~al.}(2005){Martins}, {Schaerer}, \&
  {Hillier}}]{Martins2005}
{Martins}, F., {Schaerer}, D., \& {Hillier}, D.~J. 2005, A\&A, 436, 1049

\bibitem[{{Melatos} {et~al.}(1995){Melatos}, {Johnston}, \&
  {Melrose}}]{Melatos1995}
{Melatos}, A., {Johnston}, S., \& {Melrose}, D.~B. 1995, MNRAS, 275, 381

\bibitem[{{Miller-Jones} {et~al.}(2018){Miller-Jones}, {Deller}, {Shannon},
  {Dodson}, {Mold{\'o}n}, {Rib{\'o}}, {Dubus}, {Johnston}, {Paredes}, {Ransom},
  \& {Tomsick}}]{MillerJones2018}
{Miller-Jones}, J.~C.~A., {Deller}, A.~T., {Shannon}, R.~M., {et~al.} 2018,
  MNRAS, 479, 4849

\bibitem[{{M{\"o}lder} {et~al.}(2021){M{\"o}lder}, {Jablonski}, {Letcher},
  {et~al.}}]{snakemake2021}
{M{\"o}lder}, F., {Jablonski}, K.~P., {Letcher}, B., {et~al.} 2021,
  F1000Research, 10, 33

\bibitem[{{Mold{\'o}n} {et~al.}(2011){Mold{\'o}n}, {Johnston}, {Rib{\'o}},
  {Paredes}, \& {Deller}}]{Moldon2011}
{Mold{\'o}n}, J., {Johnston}, S., {Rib{\'o}}, M., {Paredes}, J.~M., \&
  {Deller}, A.~T. 2011, ApJL, 732, L10

\bibitem[{{Negueruela} {et~al.}(2011)}]{Negueruela2011}
{Negueruela}, I. {et~al.} 2011, ApJL, 732, L11

\bibitem[{{Okazaki} {et~al.}(2011){Okazaki}, {Nagataki}, {Naito}, {Kawachi},
  {Hayasaki}, {Owocki}, \& {Takata}}]{Okazaki2011}
{Okazaki}, A.~T., {Nagataki}, S., {Naito}, T., {et~al.} 2011, PASJ, 63, 893

\bibitem[{{\"Ozel} \& {Freire}(2016)}]{Ozel2016}
{\"Ozel}, F. \& {Freire}, P. 2016, ARA\&A, 54, 401

\bibitem[{{Pavlovski} {et~al.}(2018){Pavlovski}, {Southworth}, \&
  {Tamajo}}]{Pavlovski2018}
{Pavlovski}, K., {Southworth}, J., \& {Tamajo}, E. 2018, MNRAS, 481, 3129

\bibitem[{{Pavlovski} {et~al.}(2023){Pavlovski}, {Southworth}, {Tkachenko},
  {Van Reeth}, \& {Tamajo}}]{Pavlovski2023}
{Pavlovski}, K., {Southworth}, J., {Tkachenko}, A., {Van Reeth}, T., \&
  {Tamajo}, E. 2023, A\&A, 671, A139

\bibitem[{{Petrov} \& {Kovalev}(2025)}]{Petrov2025}
{Petrov}, L. \& {Kovalev}, Y.~Y. 2025, ApJS, 276, 38

\bibitem[{{Renzo} \& {G{\"o}tberg}(2021)}]{Renzo2021}
{Renzo}, M. \& {G{\"o}tberg}, Y. 2021, ApJ, 923, 277

\bibitem[{{Rivinius} {et~al.}(2013){Rivinius}, {Carciofi}, \&
  {Martayan}}]{Rivinius2013}
{Rivinius}, T., {Carciofi}, A.~C., \& {Martayan}, C. 2013, A\&ARv, 21, 69

\bibitem[{{Schneider} {et~al.}(2021){Schneider}, {Podsiadlowski}, \&
  {M{\"u}ller}}]{Schneider2021}
{Schneider}, F.~R.~N., {Podsiadlowski}, P., \& {M{\"u}ller}, B. 2021, A\&A,
  645, A5

\bibitem[{{Shannon} {et~al.}(2014){Shannon}, {Johnston}, \&
  {Manchester}}]{Shannon2014}
{Shannon}, R.~M., {Johnston}, S., \& {Manchester}, R.~N. 2014, MNRAS, 437, 3255

\bibitem[{{Sukhbold} {et~al.}(2016){Sukhbold}, {Ertl}, {Woosley}, {Brown}, \&
  {Janka}}]{Sukhbold2016}
{Sukhbold}, T., {Ertl}, T., {Woosley}, S.~E., {Brown}, J.~M., \& {Janka}, H.-T.
  2016, ApJ, 821, 38

\bibitem[{{Tavani} \& {Arons}(1997)}]{Tavani1997}
{Tavani}, M. \& {Arons}, J. 1997, ApJ, 477, 439

\bibitem[{{Tkachenko} {et~al.}(2020){Tkachenko}, {Pavlovski}, {Johnston},
  {Pedersen}, {Michielsen}, {Bowman}, {Southworth}, {Tsymbal}, \&
  {Aerts}}]{Tkachenko2020}
{Tkachenko}, A., {Pavlovski}, K., {Johnston}, C., {et~al.} 2020, A\&A, 637, A60

\bibitem[{{Torres} {et~al.}(2010){Torres}, {Andersen}, \&
  {Gim{\'e}nez}}]{Torres2010}
{Torres}, G., {Andersen}, J., \& {Gim{\'e}nez}, A. 2010, A\&ARv, 18, 67

\bibitem[{{Townsend} {et~al.}(2004){Townsend}, {Owocki}, \&
  {Howarth}}]{Townsend2004}
{Townsend}, R.~H.~D., {Owocki}, S.~P., \& {Howarth}, I.~D. 2004, MNRAS, 350,
  189

\bibitem[{{van Soelen} {et~al.}(2012){van Soelen}, {Meintjes}, {Odendaal}, \&
  {Townsend}}]{vanSoelen2012}
{van Soelen}, B., {Meintjes}, P.~J., {Odendaal}, A., \& {Townsend}, L.~J. 2012,
  MNRAS, 426, 3135

\bibitem[{{van Soelen} {et~al.}(2016){van Soelen}, {V{\"a}is{\"a}nen},
  {Odendaal}, {Klindt}, {Sushch}, \& {Meintjes}}]{vanSoelen2016}
{van Soelen}, B., {V{\"a}is{\"a}nen}, P., {Odendaal}, A., {et~al.} 2016, MNRAS,
  455, 3674

\bibitem[{{Wang} {et~al.}(2004){Wang}, {Johnston}, \& {Manchester}}]{Wang2004}
{Wang}, N., {Johnston}, S., \& {Manchester}, R.~N. 2004, MNRAS, 351, 599

\bibitem[{{Weng} {et~al.}(2022){Weng}, {Qian}, {Wang}, {Torres}, {Papitto},
  {Jiang}, {Xu}, {Li}, {Yan}, {Liu}, {Ge}, \& {Yuan}}]{Weng2022}
{Weng}, S.-S., {Qian}, L., {Wang}, B.-J., {et~al.} 2022, Nature Astronomy, 6,
  698

\bibitem[{{Yoneda} {et~al.}(2020){Yoneda}, {Makishima}, {Enoto}, {Khangulyan},
  {Matsumoto}, \& {Takahashi}}]{Yoneda2020}
{Yoneda}, H., {Makishima}, K., {Enoto}, T., {et~al.} 2020, Phys. Rev. Lett.,
  125, 111103

\bibitem[{{You} {et~al.}(2025){You}, {Zhu}, {Liu}, {M{\"u}ller}, {Heger},
  {Stevenson}, {Thrane}, {Chen}, {Sun}, {Lasky}, {Galloway}, {Hobbs},
  {Manchester}, {Gao}, \& {Zhu}}]{You2025}
{You}, Z.-Q., {Zhu}, X., {Liu}, X., {et~al.} 2025, Nature Astronomy, 9, 552

\bibitem[{{Zhou} {et~al.}(2025){Zhou}, {You}, {Li}, {Liu}, {Zhu}, \&
  {Zhu}}]{Zhou2025}
{Zhou}, L., {You}, Z.-Q., {Li}, L., {et~al.} 2025, ApJL, 993, L16

\end{thebibliography}

\begin{appendix}

\section{VLBI astrometry}
\label{sec:vlbi}

Table~\ref{tab:vlbi} lists the VLBI positions of PSR~B1259$-$63 used in our fit.
Starting from the full-precision measurements of \citet{MillerJones2018} (before
the rounding applied in their Tables~1 and~2), we updated the reference frame
from their adopted \texttt{rfc\_2010c} position of the VLBI calibrator
J1256$-$6449 to the current Radio Fundamental Catalog solution
\texttt{rfc\_2026c} \citep{Petrov2025}.
\citet[Sect.~2]{MillerJones2018} fixed J1256$-$6449 at its \texttt{rfc\_2010c}
position, $12^{\mathrm{h}}56^{\mathrm{m}}03\fs4032$,
$-64\degr49\arcmin14\farcs814$, whereas \texttt{rfc\_2026c} places it at
$12^{\mathrm{h}}56^{\mathrm{m}}03\fs403245$, $-64\degr49\arcmin14\farcs81747$,
$0.29$~mas east and $3.47$~mas south of that position. We applied this common
shift to every epoch of \citet{MillerJones2018} to obtain the positions listed
in Table~\ref{tab:vlbi}. Across the $1.2^{\circ}$ separation between the VLBI calibrator and the pulsar,
spherical-projection corrections are below $0.1$~mas, well within the VLBI
calibrator uncertainty. The
\texttt{rfc\_2026c} position uncertainty of J1256$-$6449 ($0.40$~mas in
$\alpha^{*}$ and $0.59$~mas in $\delta$, with correlation $0.43$) is common to
all epochs, so it is omitted from the per-epoch uncertainties in
Table~\ref{tab:vlbi} and instead sets the absolute uncertainty of the fitted
VLBI-minus-\textit{Gaia} frame offsets (Sect.~\ref{sec:results}).

\begin{table*}[htbp]
\caption{VLBI astrometry of PSR~B1259$-$63 from \citet{MillerJones2018},
shifted from the \texttt{rfc\_2010c} to the \texttt{rfc\_2026c} position of the
VLBI calibrator J1256$-$6449 (Appendix~\ref{sec:vlbi}).}
\label{tab:vlbi}
\centering
\renewcommand{\arraystretch}{1.3}
\begin{tabular}{rrcrcr}
\hline
\hline
MJD & $\sigma_{\mathrm{MJD}}$ & $\alpha$ (J2000) & $\sigma_{\alpha}$ & $\delta$ (J2000) & $\sigma_{\delta}$ \\
 & (d) & & (s) & & ($\arcsec$) \\
\hline
56368.62306 & 0.24661 & $13^{\mathrm{h}}02^{\mathrm{m}}47\fs63988993$ & 0.000025323 & $-63\degr50\arcmin08\farcs634368$ & 0.00016759 \\
56520.20552 & 0.24273 & $13^{\mathrm{h}}02^{\mathrm{m}}47\fs63948766$ & 0.000035468 & $-63\degr50\arcmin08\farcs633632$ & 0.00023010 \\
56750.58394 & 0.24568 & $13^{\mathrm{h}}02^{\mathrm{m}}47\fs63915564$ & 0.000020957 & $-63\degr50\arcmin08\farcs632821$ & 0.00014373 \\
56811.39645 & 0.22483 & $13^{\mathrm{h}}02^{\mathrm{m}}47\fs63877381$ & 0.000018167 & $-63\degr50\arcmin08\farcs631626$ & 0.00013322 \\
57106.58434 & 0.24539 & $13^{\mathrm{h}}02^{\mathrm{m}}47\fs63762936$ & 0.000021319 & $-63\degr50\arcmin08\farcs634017$ & 0.00015305 \\
57219.29268 & 0.24538 & $13^{\mathrm{h}}02^{\mathrm{m}}47\fs63724329$ & 0.000023484 & $-63\degr50\arcmin08\farcs634429$ & 0.00015352 \\
57293.12560 & 0.24568 & $13^{\mathrm{h}}02^{\mathrm{m}}47\fs63706800$ & 0.000022514 & $-63\degr50\arcmin08\farcs634554$ & 0.00014812 \\
57408.74941 & 0.24444 & $13^{\mathrm{h}}02^{\mathrm{m}}47\fs63679638$ & 0.000026149 & $-63\degr50\arcmin08\farcs635359$ & 0.00032207 \\
57565.36490 & 0.23521 & $13^{\mathrm{h}}02^{\mathrm{m}}47\fs63628673$ & 0.000020380 & $-63\degr50\arcmin08\farcs635948$ & 0.00015763 \\
57773.81142 & 0.22340 & $13^{\mathrm{h}}02^{\mathrm{m}}47\fs63597073$ & 0.000018323 & $-63\degr50\arcmin08\farcs635910$ & 0.00013745 \\
57977.20531 & 0.24225 & $13^{\mathrm{h}}02^{\mathrm{m}}47\fs63551825$ & 0.000012721 & $-63\degr50\arcmin08\farcs634213$ & 0.00009454 \\
\hline
\hline
\end{tabular}
\tablefoot{Uncertainties are one-sigma. On the sky, the R.A. uncertainty is $\sigma_{\alpha^{*}} = 15\,\sigma_{\alpha}\cos\delta$ in arcseconds.}
\end{table*}

\section{Astrometric model}
\label{sec:astrometricmodel}

This appendix gives the equations that predict each measurement from the
parameters of Sect.~\ref{sec:model}, and the likelihood that compares the
predictions with the data. The \textit{Gaia} prediction has the form of the
single-source and Keplerian along-scan model of \citet[their
Eqs.~1--10]{Holl2023}, with the stellar orbit tied to the pulsar orbit through
the mass ratio.

\subsection{Orbital motion}

The pulsar is displaced from the barycentre by
\begin{equation}
\Delta\alpha^{*}_{\mathrm p} = B X + G Y , \qquad
\Delta\delta_{\mathrm p} = A X + F Y ,
\label{eq:orbitpulsar}
\end{equation}
where $X = \cos E - e$ and $Y = \sqrt{1-e^2}\,\sin E$ are the elliptical
rectangular coordinates of the orbit, with the eccentric anomaly $E$ from
Kepler's equation at the timing elements, and $A$, $B$, $F$, and $G$ are the
Thiele--Innes constants of an orbit of angular semi-major axis
$\theta_{\mathrm p}$, inclination $i$, node $\Omega$, and the timing longitude
of periastron $\omega$, as defined by \citet[their Appendix~A]{Halbwachs2023}.
LS~2883 moves in opposite phase on an orbit smaller by the mass ratio,
$(\Delta\alpha^{*}_\star, \Delta\delta_\star) =
-(\Delta\alpha^{*}_{\mathrm p}, \Delta\delta_{\mathrm p})/q$.

The node longitude $\Omega$ is the position angle of a node, measured from north
through east, and $i > 90^{\circ}$ corresponds to clockwise motion on the sky.
Because $\omega$ is the timing longitude of periastron, measured from the node
at which the pulsar recedes from the observer, $\Omega$ is the position angle of
that node and is determined over the full circle, whereas an astrometric orbit
alone restricts it to $0^{\circ}$--$180^{\circ}$ \citep{Halbwachs2023}.

\subsection{Predicted measurements}

The time from the reference epoch $t_{\mathrm{ref}} = {}$MJD~\GMReferenceEpoch{}
is $\tau = (t - t_{\mathrm{ref}})/(365.25~\mathrm{d})$. The VLBI position of the
pulsar, as offsets $\Delta\alpha^{*} = (\alpha - \alpha_0)\cos\delta_0$ and
$\Delta\delta = \delta - \delta_0$ from the reference position, is predicted as
\begin{equation}
\begin{split}
\Delta\alpha^{*} &= \mu_{\alpha^{*}}\,\tau + \varpi\,\Pi_{\alpha}(t)
+ \Delta\alpha^{*}_{\mathrm p}(t) + \Delta\alpha^{*}_{\mathrm{frame}} , \\
\Delta\delta &= \mu_{\delta}\,\tau + \varpi\,\Pi_{\delta}(t)
+ \Delta\delta_{\mathrm p}(t) + \Delta\delta_{\mathrm{frame}} ,
\end{split}
\label{eq:vlbimodel}
\end{equation}
where $\Pi_{\alpha}$ and $\Pi_{\delta}$ are the parallax factors from the
barycentric position of the Earth, taken from the built-in ephemeris of
Astropy, and the frame offsets, VLBI minus \textit{Gaia},
\begin{equation}
\Delta\alpha^{*}_{\mathrm{frame}} = (\alpha_{\mathrm{VLBI}} -
\alpha_{\textit{Gaia}})\cos\delta , \qquad
\Delta\delta_{\mathrm{frame}} = \delta_{\mathrm{VLBI}} - \delta_{\textit{Gaia}} ,
\label{eq:frameoffsets}
\end{equation}
enter only the VLBI prediction. Each \textit{Gaia} abscissa, the along-scan
position of the photocentre in a tangent-plane coordinate system centred on a
reference point $(\alpha_{\mathrm r}, \delta_{\mathrm r})$ supplied with the
epoch astrometry, is predicted as
\begin{equation}
\begin{split}
\eta^{\mathrm{model}} ={}& \left[(\alpha_0 - \alpha_{\mathrm r})\cos\delta_0
+ \mu_{\alpha^{*}}\,\tau + \Delta\alpha^{*}_\star(t)\right]\sin\psi \\
&+ \left[\delta_0 - \delta_{\mathrm r} + \mu_{\delta}\,\tau
+ \Delta\delta_\star(t)\right]\cos\psi + \varpi\,f_{\varpi} ,
\end{split}
\label{eq:gaiamodel}
\end{equation}
where the scan angle $\psi$, measured from local north through east, and the
along-scan parallax factor $f_{\varpi}$ are supplied with each abscissa, as
defined for the \textit{Gaia} epoch astrometry by \citet[their
Appendix~B]{GaiaBH3Discovery2024}.

Both predictions are evaluated at the epoch of each measurement, on the time
scale of its data set. The Earth ephemeris treats both scales as UTC. The offset
of about 1.5~minutes between MJD(TCB) and MJD(UTC) at these epochs displaces the
Earth by $\approx 2\times10^{-5}$~au and shifts the orbital phase by less than
$10^{-6}$ of a cycle, both far below the along-scan uncertainties. The model
contains no further terms: the perspective acceleration of the barycentre is
evaluated in Appendix~\ref{sec:acceleration}, and the light travel time across
the binary, which is not corrected, displaces either body by at most
$5.4\times10^{-4}$ of its angular semi-major axis.

\subsection{Likelihood}
\label{sec:likelihoodmethod}

Each \textit{Gaia} abscissa carries its delivered formal along-scan uncertainty
$\sigma_{jk}$ (CCD observation $k$ of transit $j$), increased in quadrature by
the per-CCD term $\sigma_0 = \GMPerCCDTerm$~mas, and an error of standard deviation
$\sigma_{\mathrm c}$ (Sect.~\ref{sec:likelihood}) is shared by every CCD
observation of the transit. The $n_j$ accepted measurements of a transit
therefore enter through the covariance
\begin{equation}
\mathsf{C}_j = \mathrm{diag}\!\left(\sigma_{j1}^2 + \sigma_0^2,\ldots,
\sigma_{jn_j}^2 + \sigma_0^2\right)
+ \sigma_{\mathrm c}^2\,\mathbf{1}\mathbf{1}^{\mathsf{T}} ,
\label{eq:gaiacov}
\end{equation}
which correlates the CCD measurements of a transit but not different transits,
so that a transit of $n$ measurements with equal delivered uncertainties
$\sigma$ constrains the model no better than
$[(\sigma^2 + \sigma_0^2)/n + \sigma_{\mathrm c}^2]^{1/2}$. Each VLBI epoch $m$
contributes the residuals $r_{\alpha^{*},m}$ and $r_{\delta,m}$ of its measured
offsets from Eq.~(\ref{eq:vlbimodel}), with the on-sky uncertainties
$\sigma_{\alpha^{*},m}$ and $\sigma_{\delta,m}$ of Table~\ref{tab:vlbi}. Up to a
constant, the log-likelihood is
\begin{equation}
\ln\mathcal{L} = -\frac{1}{2}\sum_{j}
\boldsymbol{r}_j^{\mathsf{T}}\mathsf{C}_j^{-1}\boldsymbol{r}_j
- \frac{1}{2}\sum_{m}\left(\frac{r_{\alpha^{*},m}^2}{\sigma_{\alpha^{*},m}^2}
+ \frac{r_{\delta,m}^2}{\sigma_{\delta,m}^2}\right) ,
\end{equation}
where $\boldsymbol{r}_j$ holds the residuals $\eta_{jk} -
\eta_{jk}^{\mathrm{model}}$ of transit $j$, with $\eta_{jk}$ the abscissae after
the colour and zero-point corrections of Sect.~\ref{sec:observations}, and the
omitted constant does not depend on the parameters because every variance is
fixed.

\section{Posterior and astrometric diagnostics}
\label{sec:diagnostics}

\subsection{The fitted motion on the sky}

\begin{figure}[htbp]
\centering
\includegraphics[width=\columnwidth]{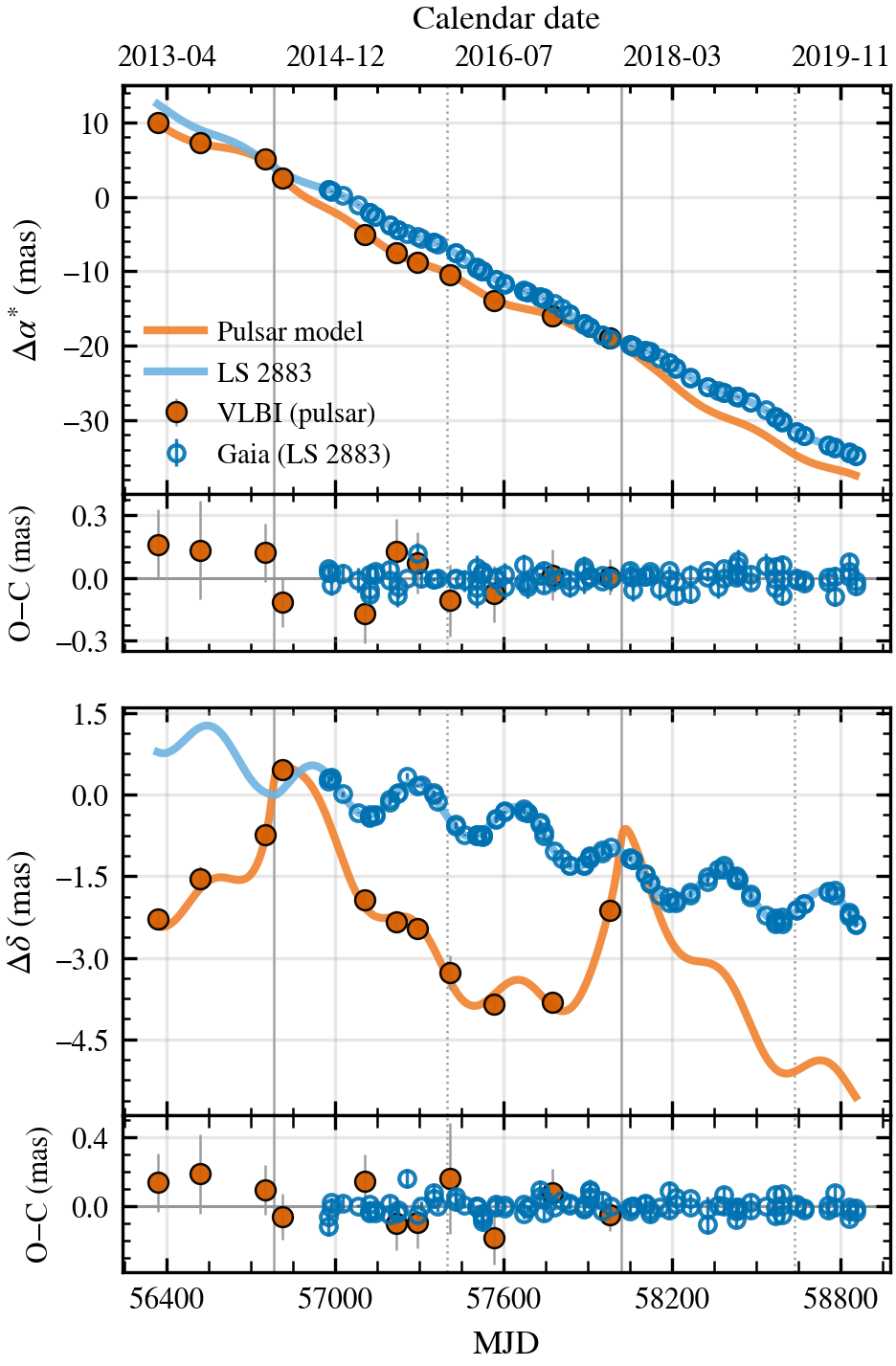}
\caption{Sky position relative to the reference position and residuals ($O-C$)
against time. The \textit{Gaia} points are reconstructed as in
Fig.~\ref{fig:gaiaal}, and the fitted VLBI-minus-\textit{Gaia} frame offset (Table~\ref{tab:solution})
has been removed from the VLBI positions. Vertical lines mark periastron (solid)
and apastron (dotted).}
\label{fig:positions}
\end{figure}

\begin{figure*}[htbp]
\centering
\includegraphics[width=\textwidth]{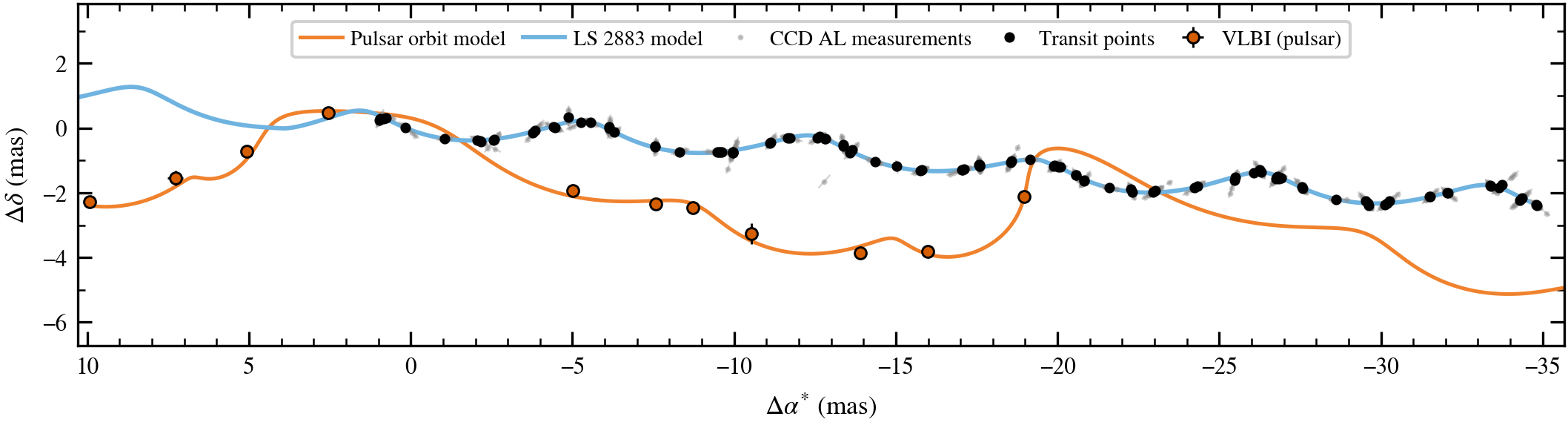}
\caption{Total sky-plane motion (proper motion, parallax, and orbit) relative to
the reference position. The \textit{Gaia} positions are reconstructed as in
Fig.~\ref{fig:gaiaal}, and the fitted VLBI-minus-\textit{Gaia} frame offset (Table~\ref{tab:solution})
has been removed from the VLBI coordinates so both data sets appear in the
\textit{Gaia}-tied frame.}
\label{fig:skytrack}
\end{figure*}

\begin{figure}[htbp]
\centering
\includegraphics[width=\columnwidth]{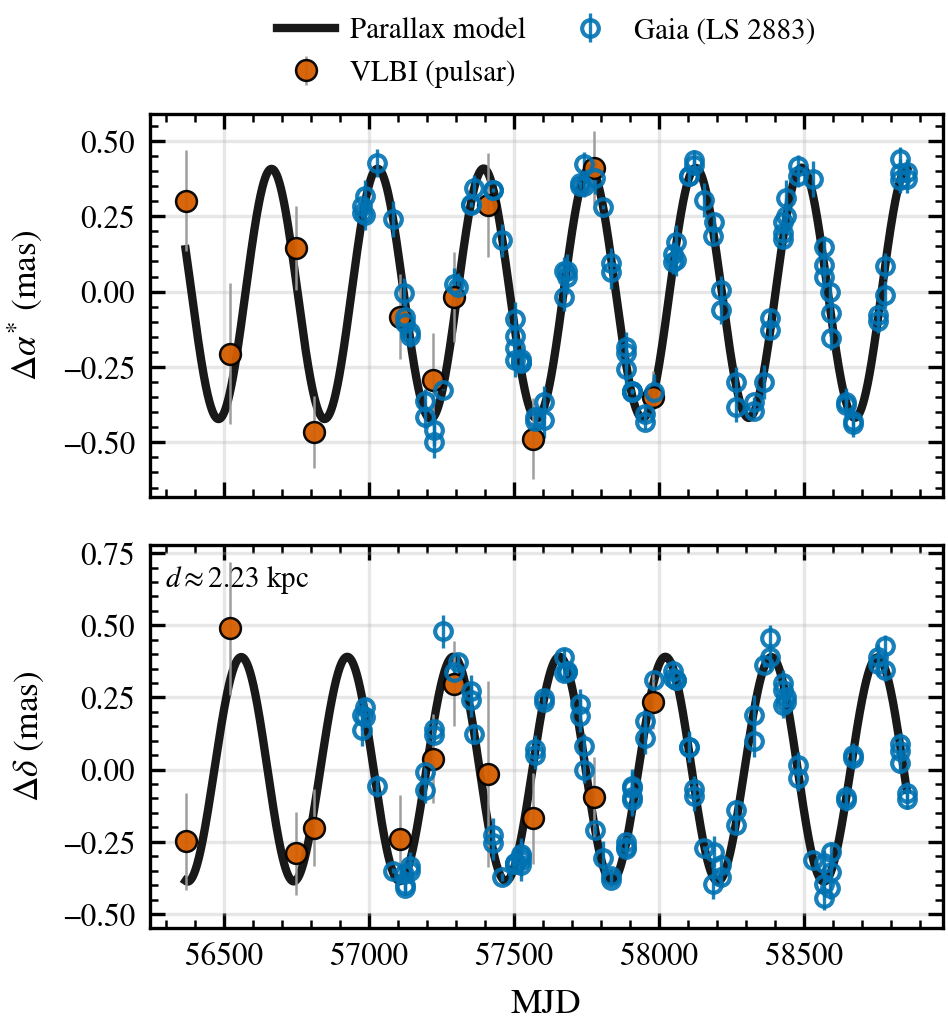}
\caption{Annual parallax signature after subtracting the fitted proper motion and
orbits from both data sets. The \textit{Gaia} points are reconstructed as in
Fig.~\ref{fig:gaiaal}, so their scatter reflects only along-scan residuals.}
\label{fig:parallax}
\end{figure}

Figure~\ref{fig:positions} shows both data sets against time with the fitted
model, and Fig.~\ref{fig:skytrack} displays the resulting two-dimensional trajectory
on the sky plane. Proper motion dominates this trajectory, whereas Fig.~\ref{fig:orbits} isolates
the orbital motion and Fig.~\ref{fig:parallax} the annual parallax.

\subsection{Sampling}

\begin{figure*}[htbp]
\centering
\includegraphics[width=\textwidth]{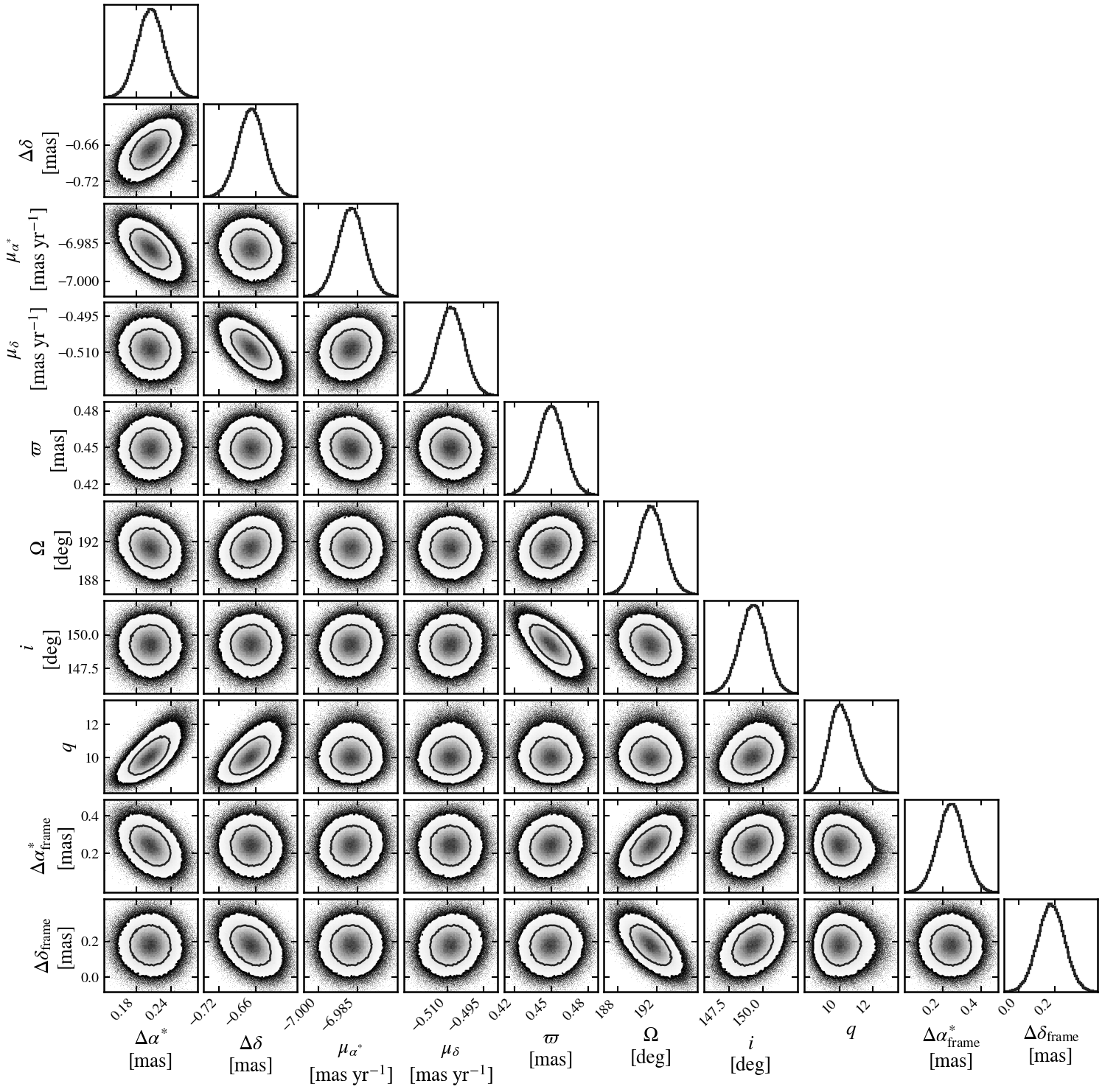}
\caption{Joint posterior of the ten sampled parameters, with 68 and 95~per~cent
two-dimensional contours and individual samples in the outer wings. The
reference coordinates $\alpha_0$ and $\delta_0$ are plotted as offsets from
their medians rounded to $10^{-6}$~deg, with $\Delta\alpha^{*}$ carrying
$\cos\delta$.}
\label{fig:corner}
\end{figure*}

The posterior was sampled with \GMWalkers{} walkers for \GMProductionSteps{}
production steps in one uninterrupted pass after 1000 burn-in steps, retaining every
\GMThinning{}th stored step, which gives \GMDrawCount{} samples. A fit is accepted
only if its median acceptance fraction lies between 0.2 and 0.6, it runs at
least 60 production steps per maximum autocorrelation time, the posterior means
of its two chain halves differ by less than a quarter of a posterior standard
deviation, and no parameter is non-finite or constant along the chain.
Figure~\ref{fig:corner} shows the joint posterior of all ten sampled parameters.

\subsection{Software}

Our analysis used \texttt{emcee} \citep{emcee2013}, Astropy
\citep{astropy2022}, NumPy \citep{numpy2020}, and
Matplotlib \citep{matplotlib2007}, orchestrated as a Snakemake workflow
\citep{snakemake2021}. The versions used were Python 3.10, \texttt{emcee} 3.1.6,
Astropy 6.1.7, NumPy 1.26.4, Matplotlib 3.10.8, and Snakemake 9.23.0.

\section{Acceleration limit}
\label{sec:acceleration}

An unseen outer companion would pull on the binary and curve the path of its
barycentre on the sky. Whereas pulsar timing constrains such a force through
$\dot{P}$, $\dot{x}$, and $\dot{\omega}$ \citep{Wang2004,Shannon2014}, which
blend several physical effects, astrometry probes the transverse components
directly. We model any secular curvature as two constant sky-plane acceleration
components, $a_{\alpha^{*}}$ and $a_{\delta}$, common to both bodies and fitted
jointly with all ten baseline parameters by adding
$\tfrac{1}{2}a_{\alpha^{*}}\tau^2$ and $\tfrac{1}{2}a_{\delta}\tau^2$ to the
barycentric motion in Eqs.~(\ref{eq:vlbimodel}) and~(\ref{eq:gaiamodel}). In the
fit with these terms, we obtain $a_{\alpha^{*}} = \GMAccelerationAlpha$ and
$a_{\delta} = \GMAccelerationDelta$~$\mu$as\,yr$^{-2}$, with zero lying inside
their joint 95~per~cent credible region. However, this result depends on the CCD
selection and on the frame model: under the DR4 non-single-star CCD selection
(Sect.~\ref{sec:robustness}) $a_\delta$ moves close to zero, whereas when a
differential proper motion between the \textit{Gaia} and VLBI frames is fitted
as well, zero falls just outside the joint 95~per~cent credible region. Because
the limit depends on these choices, we report it only as an acceleration upper
limit and do not convert it into exclusion bounds on a third body. Across all of
these checks, the component masses remain well within their adopted credible
intervals.

Our 95~per~cent credible upper limit on the acceleration magnitude is
\GMAccelerationLimit~$\mu$as\,yr$^{-2}$, corresponding to a transverse
barycentric acceleration of \GMAccelerationTransverse~m\,s$^{-2}$ at our measured
distance. This value is a marginal posterior percentile rather than a detection
threshold. Adopting a prior flat in acceleration magnitude rather than in
Cartesian components gives \GMAccelerationLimitFlat~$\mu$as\,yr$^{-2}$, and we
quote the more conservative value. Two smooth physical effects lie far below
this limit: perspective acceleration contributes
\GMAccelerationPerspective~m\,s$^{-2}$ per 100~km\,s$^{-1}$ of systemic radial
velocity, and the differential Galactic acceleration between LS~2883 and the
Solar System barycentre is $\sim 10^{-10}$~m\,s$^{-2}$, comparable to the Solar
System's own acceleration \citep{GaiaAcceleration2021}.

The complete-mission acceleration limit quoted in Sect.~\ref{sec:prospects}
comes from simulated extensions of our DR4 data set. For each transit that GOST
schedules after the final delivered epoch (assuming all are usable), we generate
synthetic abscissae from our adopted orbit with zero acceleration. Their per-CCD
uncertainties are resampled transit by transit from the delivered data and
scaled to the residual scatter, and we add an empirical transit-level error.
Keeping the delivered \textit{Gaia} transits and VLBI positions unchanged, we
refit five independent noise realisations under that calibrated covariance
model.

\end{appendix}

\end{document}